\documentclass[%
 reprint,
 amsmath,amssymb,
 aps,
prl,
floatfix,
]{revtex4-2}

\usepackage{graphicx}
\usepackage{dcolumn}
\usepackage{bm}
\usepackage{amsmath,amssymb}
\usepackage{cancel}

\usepackage{tikz}

\usepackage{multirow}
\usepackage{array}

\usepackage[colorlinks=true,bookmarks=false,citecolor=blue,urlcolor=blue]{hyperref}

\begin{document}

\title{Enhanced Odd Diffusion in Synthetic Antiferromagnets}

\author{Anton V. Hlushchenko$^1$}
\email{glushchenko.ant@gmail.com}

\author{Erik Kalz$^2$}
\thanks{A. V. H. and E. K. contributed equally to this work.}
\email{erikkalz98@gmail.com}

\author{Mykhailo I. Bratchenko$^1$}
\email{bratchenko.misha@gmail.com}

\author{Samudrajit Thapa$^{3,4}$}
\email{s.thapa@iitg.ac.in}

\author{Levan Chotorlishvili$^{5}$}
\email{l.chotorlish@prz.edu.pl}

\author{Stuart~S.~P.~Parkin$^6$}
\email{parkin@mpi-halle.mpg.de}

\author{Aleksei V. Chechkin$^{1,4,6,7}$}
 \email{achechkin@mpi-halle.mpg.de}

\affiliation{$^1$National Science Center "Kharkiv Institute of Physics and Technology", 61108 Kharkiv, Ukraine}
\affiliation{$^2$Institute for Physics and Astronomy, University of Potsdam, 14469  Potsdam, Germany}
\affiliation{$^3$Department of Physics, Indian Institute of Technology Guwahati, Guwahati 781039, Assam, India}
\affiliation{$^4$Asia Pacific Centre for Theoretical Physics, Pohang 37673, Republic of Korea}
\affiliation{$^5$Department of Physics and Medical Engineering, Rzeszow University of Technology, 35-959 Rzeszow Poland}
\affiliation{$^6$Max Planck Institute of Microstructure Physics, 06120 Halle, Germany}
\affiliation{$^7$Faculty of Pure and Applied Mathematics, Wrocław University of Science and Technology, 50-370 Wrocław, Poland}

\date{\today}

\begin{abstract}

\noindent Odd diffusion, characterized by an antisymmetric contribution to the diffusion tensor, has been studied in colloidal and biological systems, where its relative magnitude typically remains below unity. Here, we show that synthetic antiferromagnets (SAFs) provide a magnetic platform for realizing strong odd diffusion of interlayer-coupled skyrmions, with the dimensionless odd-diffusivity parameter reaching and exceeding unity. 
Developing a stochastic Thiele theory, we find that the center-of-mass motion exhibits two distinct diffusive regimes, with an enhanced diffusivity at long times and a relaxation crossover governed by the odd-diffusivity parameter.
We further demonstrate contrasting consequences for spatial and temporal readout of SAF skyrmions: enhanced diffusion broadens spatial distributions, whereas faster drift enables more reliable first-passage-time detection compared with ferromagnetic skyrmions.
We also show that material parameters control the diffusion amplitude and crossover timescale, allowing the probabilistic response of driven skyrmions to be tuned. These results highlight the potential of SAF skyrmions for probabilistic information processing.
\end{abstract}

\maketitle

{\textit{Introduction.}} Odd diffusion arises when the diffusion tensor acquires an
antisymmetric component in two dimensions~\cite{fruchart2023odd}. Such odd transport is
constrained by the Onsager--Casimir reciprocity relations
~\cite{casimir1945onsager}. For equilibrium systems, the
fluctuation-dissipation relation connects diffusion to dissipation,
while the odd character of diffusion can be characterized by a
dimensionless odd-diffusivity parameter $\kappa$, defined by the ratio of the
antisymmetric and symmetric parts of the diffusion tensor.

The odd contribution can remain hidden in simple observables. For
freely diffusing particles, the mean-squared displacement retains a
linear-in-time form, making the odd component difficult to distinguish
from ordinary diffusion. Odd transport becomes manifest when
additional structure or constraints are present, for example through
confining boundaries~\cite{abdoli2020stationary}, interparticle
collisions~\cite{kalz2022collisions}, or internal degrees of freedom
~\cite{wojcik2026chiral}. These settings can produce nontrivial
transport effects above characteristic values of $\kappa$, including
enhanced self-diffusion~\cite{Kalz2022}, transport reversals
~\cite{kalz2026reversal,faedi2026mobility}, suppression of
motility-induced phase separation~\cite{Ma2022,Bickmann2022}, and
changes in collective-mode propagation~\cite{scheibner2020odd}.
Related signatures also arise in other transport coefficients, such
as the bulk odd viscosity~\cite{soni2019odd}.

The magnitude of the odd response in established realizations is,
however, often limited. For a micron-sized charged colloid in water
under a magnetic field, $\kappa\ll1$ for fields that can be sustained
continuously~\cite{chun2018emergence}. Rheotaxis experiments yield
$\kappa\lesssim0.3$ for \emph{Bacillus subtilis}~\cite{marcos2012bacterial}
and $\kappa\lesssim0.6$ for \emph{Escherichia coli} bacteria~\cite{jing2020chirality}.
However, values well above unity have been reported for active chiral granular
particles~\cite{caprini2026active}.

Magnetic skyrmions provide a distinct realization of odd transport, manifested in the skyrmion Hall effect~\cite{Nagaosa2013,Litzius2017,Jiang2017,Yang_APR_2024}. Experimental measurements correspond to $\kappa\lesssim0.6$
~\cite{litzius2017skyrmion,jiang2017direct}. Because the Hall effect is determined by the topological structure of the skyrmion,
the corresponding odd transport is related to material and texture
parameters and can therefore vary substantially between different
systems. In particular, values of $\kappa$ of order ten have been predicted for certain skyrmion systems~\cite{Reichhardt2022RMP}.

This physics is particularly relevant for synthetic antiferromagnets (SAFs), where skyrmions with opposite topological charges are coupled
across the multilayer through an interlayer antiferromagnetic exchange
interaction. This gyrotropic coupling suppresses the skyrmion Hall effect while preserving high current-driven velocities~\cite{Legrand2020,Juge2022,
Pham_Science_2024,Mallick2024,Gobel2025TopologicalOrbitalHall,Matthies2026TwinSkyrmions}. Room-temperature SAF skyrmions and
nearly Hall-free current-driven transport have been demonstrated
experimentally, while their creation, manipulation, stability, and
dynamics remain active areas of research~\cite{Chen2020NanoLett,Chen2022,
Zhao2023AFM,Correia2024,Menezes2026,Liu2022,Aldarawsheh2024,Geng2026}.

In this work, we establish SAF skyrmions as a platform for odd diffusion. Developing a stochastic Thiele theory, we find two distinct diffusive regimes governed by the odd-diffusivity parameter $\kappa$. Combining analytical theory with micromagnetic simulations, we demonstrate how odd diffusion shapes current-driven transport, spatial and temporal readout, and first-passage statistics, with implications for information-delivery reliability and tunable probabilistic operation in skyrmion-based spintronic devices.

\begin{figure}
\centering
\includegraphics[width=\columnwidth]{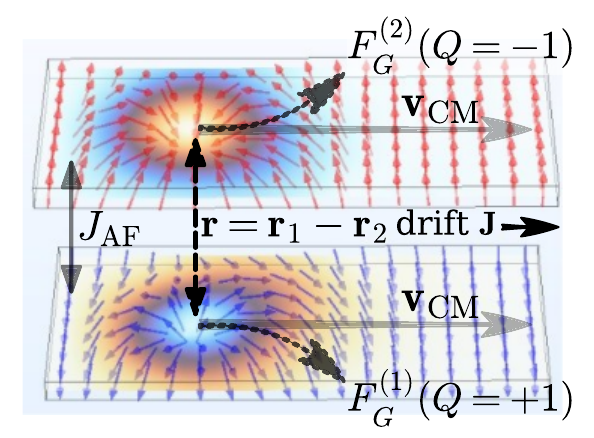}
\caption{\label{Fig0}
The schematic illustrates the coupled SAF skyrmion pair.
}
\end{figure}

{\textit{Model.}} We consider a SAF consisting of two ferromagnetic layers hosting skyrmions with opposite topological charges, as illustrated schematically in the Fig.~\ref{Fig0}. The inset indicates the interlayer antiferromagnetic coupling $J_{\rm AF}$, the bond vector  $\mathbf r=\mathbf r_1-\mathbf r_2$ {between the two skyrmions at positions $\mathbf{r}_1$ and $\mathbf {r}_2$}, the center-of-mass drift velocity $\mathbf v_{\rm CM}$, and the gyrotropic forces $\mathbf F_G^{(i)}$ associated with the skyrmions' opposite topological charges $Q=\pm1$. Consequently, the gyrotropic coefficients satisfy $G_1=-G_2=G$, while the dissipative parameters are assumed identical in both layers, $\alpha_1=\alpha_2=\alpha$ and $D_1=D_2=D$. Our model builds on established descriptions of coupled skyrmions in SAFs~\cite{Panigrahy_PRB_2022,Pham_Science_2024}. The stochastic dynamics of the skyrmion centers $\mathbf r_1$ and $\mathbf r_2$ is governed by the coupled overdamped Thiele equations
\begin{equation}
\begin{aligned}
\hat{\Gamma}_1\dot{\mathbf r}_1
&=
-k(\mathbf r_1-\mathbf r_2)
+\boldsymbol{\xi}_1(t),
\\
\hat{\Gamma}_2\dot{\mathbf r}_2
&=
-k(\mathbf r_2-\mathbf r_1)
+\boldsymbol{\xi}_2(t),
\end{aligned}
\label{eq:thiele}
\end{equation}
where $\hat{\Gamma}_{1,2}=\alpha D\hat I\pm G\hat\varepsilon$ are the friction tensors, with \(\hat I\) and \(\hat\varepsilon\) denoting the two-dimensional identity and Levi-Civita tensors, respectively. The opposite signs of their gyrotropic terms reflect the opposite topological charges of the two skyrmions. The parameter $k=J_{\rm AF}D$ is the effective harmonic coupling originating from the interlayer antiferromagnetic exchange interaction. The derivation of Eq.~(\ref{eq:thiele}) is provided in
Secs.~I--III of the Supplemental Material (SM)
\cite{supplemental_material}.

In the overdamped limit, the thermal forces in Eq.~(\ref{eq:thiele}) do not obey ordinary white-noise correlations but instead satisfy a tensorial fluctuation-dissipation relation,
\begin{equation}
\begin{aligned}
\left\langle
\boldsymbol{\xi}_i(t)\otimes
\boldsymbol{\xi}_j^{\mathrm T}(s)
\right\rangle
={}&
k_{\mathrm B}T\,\delta_{ij}
\Big[
\hat{\Gamma}_i^{-1}\delta_+(t-s)
\\
&\quad+
\left(\hat{\Gamma}_i^{-1}\right)^{\mathrm T}
\delta_-(t-s)
\Big].
\end{aligned}
\label{eq:eta_corr_dimer}
\end{equation}
Here, $\delta_\pm$ denote one-sided Dirac distributions supported on the positive and negative half-axes, respectively. They account for the proper inversion of the gyrotropic operator required to preserve time-reversal symmetry in the overdamped description~\cite{chun2018emergence}.  Thus, although the thermal forces in the two layers are statistically independent, their temporal correlations are nontrivial and contain an antisymmetric contribution originating from the gyrotropic response. Equivalently, the two layers possess diffusion tensors,
\begin{equation}
\hat{\mathcal D}_1
=
k_{\mathrm B}T\,\hat{\Gamma}_1^{-1}
={k_{\mathrm B}T\,(\hat{\Gamma}_2^{-1})^{\mathrm T}= }
\hat{\mathcal D}_2^{\mathrm T}.
\end{equation}

To separate the translational and internal dynamics, we introduce the center-of-mass (CM) coordinate $\mathbf R=(\mathbf r_1+\mathbf r_2)/2$ and the bond vector $\mathbf r=\mathbf r_1-\mathbf r_2$, describing the collective motion of the SAF pair and its internal degree of freedom, respectively. Defining the dimensionless odd-diffusivity parameter $\kappa=G/(\alpha D)$ and the noise combinations $\boldsymbol{\xi}_\pm=\boldsymbol{\xi}_1\pm\boldsymbol{\xi}_2$, the equations of motion become
\begin{equation}
\label{eq:SAF_COM_bond}
\begin{aligned}
\dot{\mathbf R}
&=
\frac{1}
{2\alpha D(1+\kappa^2)}
\left[
\boldsymbol{\xi}_+
-\kappa\hat{\varepsilon}\boldsymbol{\xi}_-
+
2k\kappa\hat{\varepsilon}\mathbf r
\right],
\\[2mm]
\dot{\mathbf r}
&=
\frac{1}
{\alpha D(1+\kappa^2)}
\left[
\boldsymbol{\xi}_-
-\kappa\hat{\varepsilon}\boldsymbol{\xi}_+
-
2k\mathbf r
\right].
\end{aligned}
\end{equation}
The transformed noise sources are ordinary independent white noises, with correlations
\begin{equation}
\begin{aligned}
\left\langle
\xi_{\pm,i}(t)\xi_{\pm,j}(s)
\right\rangle
&=
4\alpha Dk_{\mathrm B}T
\delta_{ij}\delta(t-s),
\\
\left\langle
\xi_{+,i}(t)\xi_{-,j}(s)
\right\rangle
&=0.
\end{aligned}
\end{equation} 
The odd character of the dynamics is encoded in the gyrotropic coupling between the collective and internal degrees of freedom through the parameter $\kappa$.

{\textit{Enhanced diffusion.}} 
The mathematical structure of Eq.~(\ref{eq:SAF_COM_bond}) closely resembles that of the magnetic Rouse dimer as introduced in Ref.~\cite{Shinde2022RouseDimerMagnetic}, where odd diffusion emerges from the interplay between elastic coupling and Lorentz-like forces (see Sec.~IV of the SM~\cite{supplemental_material}). 
The mean-square displacements (MSDs) read
\begin{equation}
\begin{aligned}
\langle R^2(t)\rangle
=&4\mathcal D\tau_\mathrm{d}\Bigg[
\frac{\kappa^2}{4}\left(1-e^{-4t/\tau_\mathrm{g}}\right)
\\
&-\kappa^2\left(1-e^{-2t/\tau_\mathrm{g}}\right)+\frac{t}{\tau_\mathrm{d}}
\Bigg].
\label{eq:MSD_COM}
\end{aligned}
\end{equation}
with $\mathcal D =k_BT/(2\alpha D)$,
and
\begin{equation}
\langle r^2(t)\rangle
=
4\mathcal D\tau_\mathrm{d}
\left(
1-e^{-4t/\tau_\mathrm{g}}
\right).
\label{eq:MSD_bond_explicit}
\end{equation}
Thus, the dynamics is governed by two characteristic timescales,
\begin{align}
\tau_\mathrm{d}=\frac{\alpha D}{k},
\quad
\tau_\mathrm{g}=(1+\kappa^2)\tau_\mathrm{d}
=
\frac{(\alpha D)^2+G^2}
{\alpha D\,k},
\end{align}
where $\tau_\mathrm{d}$ is the intrinsic dissipative timescale
associated with the interlayer coupling, while
$\tau_\mathrm{g}$ is the gyrotropically renormalized timescale
governing the relaxation of the coupled dynamics.

Equation~(\ref{eq:MSD_COM}) reveals two distinct diffusive
asymptotes in the CM dynamics. At short times,
$t\ll\tau_{\mathrm{d}}$, the CM MSD
grows linearly with time and is characterized by the effective diffusion
coefficient
$\mathcal D_{\rm short}=k_BT/[2\alpha D(1+\kappa^2)]$.
At long times, $t\gg\tau_{\mathrm{g}}$, the internal degree of
freedom has relaxed and the linear in time diffusion of SAF pair is characterized by the diffusion coefficient
$\mathcal D_{\rm long}=k_BT/(2\alpha D)$. The ratio of the two
asymptotic diffusion coefficients is
$\mathcal D_{\rm long}/\mathcal D_{\rm short}=1+\kappa^2$.
At intermediate times, $\tau_{\mathrm{d}}\lesssim t
\lesssim\tau_{\mathrm{g}}$, the CM dynamics crosses over between
these two diffusive regimes. 

The bond-vector fluctuations (\ref{eq:MSD_bond_explicit}) therefore relax exponentially towards the thermal equilibrium value
\(\langle r^2\rangle_{\rm eq}
=4\mathcal D\tau_{\rm int}
={2k_BT}/{k}\),
with a characteristic relaxation time \(\tau_{\rm gyro}/4\). Since the equilibrium fluctuation amplitude is inversely proportional to the interlayer coupling strength, stronger coupling suppresses thermal fluctuations of the relative skyrmion displacement. This highlights the role of interlayer coupling in SAF skyrmion dynamics, which has also been studied in the context of maximizing skyrmion drift velocity~\cite{Panigrahy_PRB_2022}.

\begin{figure}
\centering
\includegraphics[width=8.9cm]{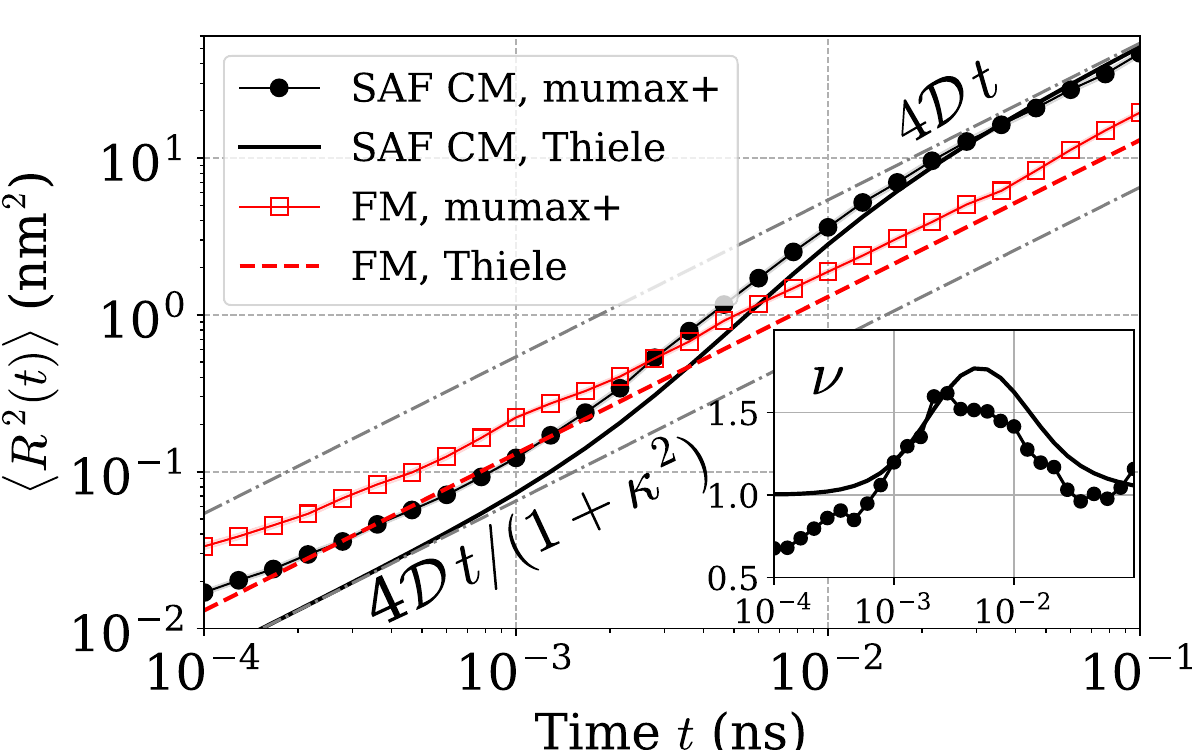}
\caption{\label{Fig1}
MSD of the SAF skyrmion center-of-mass 
$\mathbf R$ compared with the MSD of an isolated
ferromagnetic skyrmion at $T=300$ K and $\kappa=2.7$. Symbols denote micromagnetic
simulations, while solid and dashed lines represent the result of the stochastic
Thiele theory. The gray dash-dotted lines indicate the short- and
long-time asymptotic regimes. The inset shows the effective dynamical exponent $\nu$ as a
function of time, illustrating the crossover in the temporal
scaling of the center-of-mass MSD.
}
\end{figure}

\begin{figure*}
\centering
\includegraphics[width=\linewidth]{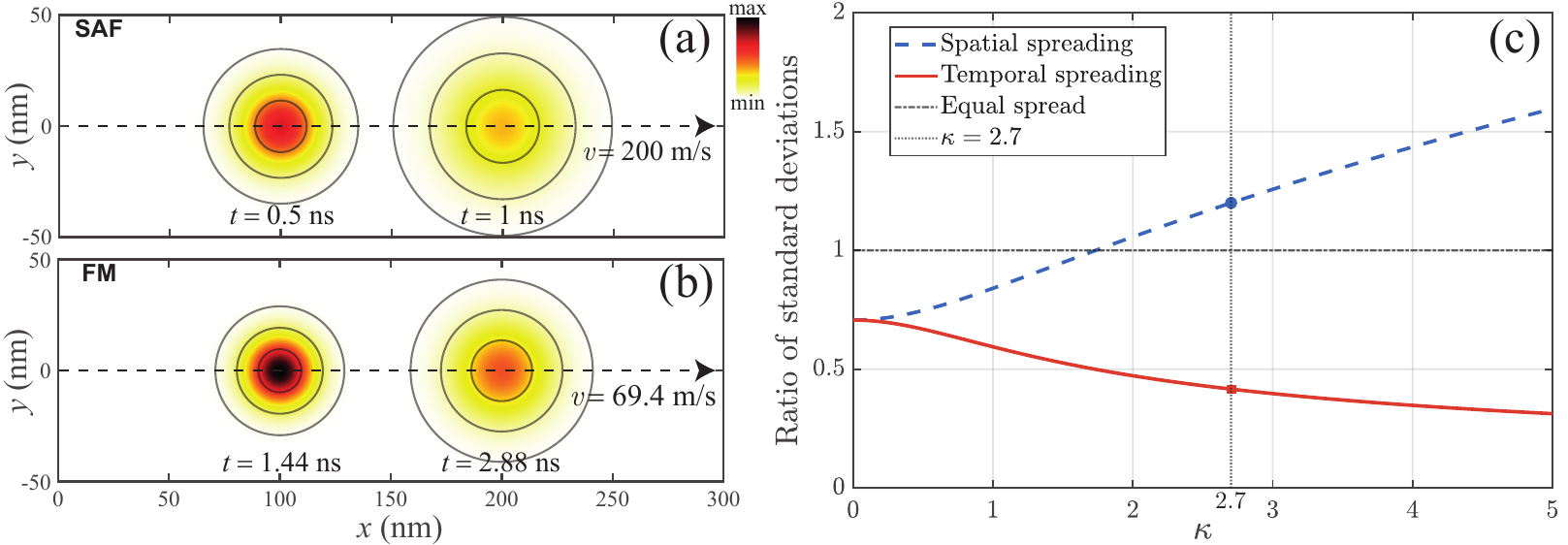}
\caption{\label{Fig2}
Spatial and temporal spreading of stochastic skyrmion transport in SAF and FM systems. (a,b) Spatial probability distributions of SAF and FM skyrmions at two propagation distances. The concentric contours indicate the $\sigma$, $2\sigma$, and $3\sigma$ levels of the Gaussian distributions. The corresponding drift velocities and propagation times are indicated in each panel. (c) Analytical ratios of the spatial and temporal standard deviations, $\sigma_x^{\rm SAF}/\sigma_x^{\rm FM}$ and $\sigma_{\tau}^{\rm SAF}/\sigma_{\tau}^{\rm FM}$, respectively, as functions of $\kappa$. These ratios quantify the relative spreading in position-based and arrival-time readout. The horizontal dashed line indicates equal spreading, while the vertical dotted line marks $\kappa=2.7$, corresponding to the parameters used in the micromagnetic simulations for the Pt/Co-based SAF multilayer structure.
}
\end{figure*}

To validate our theoretical predictions for odd diffusion in SAF skyrmions, we performed micromagnetic simulations and compared the results with the stochastic Thiele theory. Figure~\ref{Fig1} compares the MSD of the SAF skyrmion center of mass with that of an isolated FM skyrmion. The SAF pair exhibits two distinct diffusive regimes, with enhanced long-time spreading relative to the FM skyrmion, consistent with the theoretical predictions. The inset shows the effective dynamical exponent $\nu(t)$, defined through the local temporal scaling of the MSD, $\langle R^2(t)\rangle\propto t^{\nu(t)}$, and illustrates the crossover between the two diffusive regimes. The MSD of the bond vector $\mathbf r$, characterizing the internal dynamics of the coupled skyrmions and its relaxation toward equilibrium, is presented in Sec.~IV of the SM~\cite{supplemental_material}. Overall, the stochastic Thiele theory and micromagnetic simulations reproduce the qualitative behavior of both the center-of-mass and bond MSDs, supporting our theoretical description of odd diffusion in SAF skyrmions.
Nevertheless, a quantitative discrepancy persists at short times. This may reflect limitations of the rigid-texture approximation underlying the Thiele description \cite{Schutte_PRB_2014}, as well as fluctuations of the effective Thiele coefficients~\cite{Hlushchenko_PRB_2026}. Incorporating higher-order spatial derivatives into the ansatz, as suggested in Ref.~\cite{Kamppeter_PRB_1999}, and accounting for fluctuations of the effective Thiele parameters may provide routes toward improving the quantitative agreement.

The material parameters used in Fig.~\ref{Fig1} are representative of those commonly considered in studies of magnetic bilayer skyrmions and SAFs~\cite{Zhang2016,Zhang_PRB_2016}. The Gilbert damping values reported for magnetic multilayers and SAF skyrmion systems span the range $\alpha=0.01$--$0.3$~\cite{Liu2024,Flacke2021,deSouzaSilva2025}. Varying $\alpha$ controls $\kappa=G/(\alpha D)$ and thus the contrast between the short- and long-time diffusion coefficients. The coupling parameter $k=J_{\rm AF}D$ provides an additional means of controlling the relaxation times and the width of the crossover. The thermal noise intensity, in turn, determines the diffusion coefficient. The dependence of the MSD, effective dynamical exponent, and
crossover characteristics on $\alpha$ and $k$, as well as the
dependence of $\kappa$ on material parameters and skyrmion radius,
are analyzed in Secs.~IV and V of the SM~\cite{supplemental_material}. These results demonstrate that odd diffusion can be tuned over a broad range of material parameters, supporting its robustness and potential experimental reproducibility.

\textit{Application to stochastic information transport.}
To assess the consequences of odd diffusion for stochastic information transport, we consider two readout strategies for skyrmions traveling along a racetrack. Spatial readout determines the position of a magnetic texture along the track, whereas temporal readout identifies the time at which it passes a fixed detection point. Both approaches have been explored experimentally using electrical detection of magnetic textures~\cite{Jeon_Science_2024,Zhao2024TMR,Beneke2025}. Here, we investigate how thermal fluctuations affect the spatial and temporal readout statistics of FM and SAF skyrmions. In racetrack-memory devices, skyrmions can be transported over hundreds of nanometers during nanosecond current pulses before reaching a readout element~\cite{Parkin2015,Parkin_2020,Gu2022,Pham_Science_2024}. For the parameters considered here, the propagation time exceeds the characteristic relaxation time $\tau_{\mathrm{g}}$, ensuring that the crossover to the long-time diffusive regime is completed before detection. 

The first-passage-time (FPT) statistics associated with temporal readout are
characterized by the mean arrival time $\langle\tau\rangle=L/v$
and its standard deviation
$\sigma_\tau=\sqrt{2\mathcal D L/v^3}$ in the long-time
drift--diffusion regime, where $L$ is the distance to the
detector~\cite{redner2001guide,Hlushchenko_PRB_2026}
(see Sec.~VI of the SM~\cite{supplemental_material}). To compare the spatial and temporal spreading of FM and SAF skyrmions under equivalent transport conditions, we choose the pulse duration for each system such that its mean displacement reaches the detector, $t_p=L/v$. The corresponding spatial standard deviation at the end of the pulse is $\sigma_x=\sqrt{2\mathcal D t_p}=\sqrt{2\mathcal D L/v}$. Thus, $\sigma_x$ and $\sigma_\tau$ characterize the spatial and temporal spreading, respectively. Their ratios for SAF and FM skyrmions are independent of the propagation distance, provided that the pulse duration is chosen as $t_p$ for each system.

Using the analytical expressions for the asymptotic diffusion coefficients,
$\mathcal D_{\rm FM}=k_{\rm B}T/[\alpha D(1+\kappa^2)]$ and
$\mathcal D_{\rm SAF}=k_{\rm B}T/(2\alpha D)$, together with the corresponding drift-velocity relation
$v_{\rm SAF}/v_{\rm FM}=\sqrt{1+\kappa^2}$, we obtain
\begin{equation}
\frac{\sigma_x^{\rm SAF}}{\sigma_x^{\rm FM}}
=
\sqrt{\frac{\sqrt{1+\kappa^2}}{2}},
\qquad
\frac{\sigma_{\tau}^{\rm SAF}}{\sigma_{\tau}^{\rm FM}}
=
\frac{1}{\sqrt{2\sqrt{1+\kappa^2}}}.
\label{eq:spatiotemporal_spreading}
\end{equation}
The derivation of these expressions is provided in Sec.~VII
of the SM~\cite{supplemental_material}.

Figure~\ref{Fig2} illustrates the resulting differences in stochastic transport. Owing to their higher drift velocity, SAF skyrmions reach a given propagation distance earlier than their FM counterparts [Figs.~\ref{Fig2}(a,b)]. At the same time, their larger asymptotic diffusion coefficient results in stronger spatial spreading. The concentric contours in Figs.~\ref{Fig2}(a,b) represent the $\sigma$, $2\sigma$, and $3\sigma$ contours of the spatial probability distributions at two propagation distances. They highlight the broader spatial distribution of SAF skyrmions, including fluctuations transverse to the direction of motion. Notably, this transverse spreading persists despite the suppression of the skyrmion Hall effect in SAFs.

The distinct behavior of spatial and temporal fluctuations is further quantified in Fig.~\ref{Fig2}(c), which shows the ratios in Eq.~(\ref{eq:spatiotemporal_spreading}) as functions of $\kappa$. The spatial spreading is more pronounced for SAF skyrmions, whereas their arrival-time distribution is progressively narrower. Thus, the relative advantage of SAF skyrmions depends on the readout strategy: enhanced diffusion increases the uncertainty in position-based readout, while their higher drift velocity reduces the uncertainty in temporal readout.

\textit{Application to probabilistic operation.}
The same first-passage framework also provides a natural route to
probabilistic operation. Consider a detector placed at a fixed distance
$L$ from the injection point and a current pulse of duration $t_p$.
In the long-time drift--diffusion regime, the longitudinal
FPT probability density is given by the
inverse-Gaussian distribution~\cite{redner2001guide}
\begin{equation}
p(\tau)=
\frac{L}{\sqrt{4\pi\mathcal D\tau^3}}
\exp\left[
-\frac{(L-v\tau)^2}{4\mathcal D\tau}
\right],
\label{eq:FPT_probabilistic}
\end{equation}
where $v$ is the drift velocity and $\mathcal D$
is the asymptotic diffusion coefficient. The probability that the
skyrmion reaches the detector during the pulse is therefore
\begin{equation}
P(t_p;v)=\Pr(\tau<t_p)=\int_0^{t_p}p(s)\,\mathrm{d}s.
\label{eq:activation_probability}
\end{equation}

The resulting activation probability exhibits a sigmoidal dependence
on the driving current density (see Sec.~VIII of the SM
\cite{supplemental_material}). The position of the sigmoid
is primarily controlled by the drift velocity, which determines the
mean arrival time, whereas its width reflects the temporal spreading
of the FPT distribution. The pulse duration provides an additional
control parameter, allowing the activation probability to be adjusted
for a given current density. Thus, the drift and diffusion
coefficients jointly determine the probabilistic response of the
skyrmion, while their dependence on the material parameters provides
additional means of tuning it.

Beyond spintronic transport, thermal skyrmion dynamics has already
been explored as a resource for probabilistic
computing. Skyrmion diffusion has been used for stochastic signal
reshuffling~\cite{Pinna2018,Zazvorka2019}, and has also inspired skyrmion-based Brownian computing approaches~\cite{Jibiki2020,Brems2021,Raab2022,Beneke2024}. The present approach provides
a complementary route to this concept, in which the binary
detection event -- arrival or non-arrival during a current pulse
-- is controlled by the competition between drift and stochastic spreading.
Repeated injection pulses can therefore generate binary outputs with
a tunable bias. In particular, the probabilistic response is governed by diffusion of SAF skyrmions, whose diffusion coefficient is enhanced compared with that of FM skyrmions. Thus, for example, efficiency of stochastic reshuffling  can be tailored through the dependence of both diffusion and drift velocity on material parameters (see Sec.~VIII of the SM~\cite{supplemental_material}).

\emph{Conclusion.} We have demonstrated that synthetic antiferromagnetic skyrmions provide a realistic magnetic realization of odd diffusion. Starting from the coupled stochastic Thiele equations, we developed an analytically tractable theory showing that skyrmion dynamics and interlayer exchange generate an intrinsic crossover between two diffusive regimes. The crossover timescale and the enhancement of long-time diffusion relative to short-time diffusion are controlled by the dimensionless odd-diffusion parameter $\kappa$, which is determined by the intrinsic material and texture parameters of the skyrmions. Micromagnetic simulations confirm the predicted crossover and the asymptotic diffusive behavior.

We further showed that odd diffusion has distinct consequences for spatial and temporal information readout. While the enhanced diffusion broadens the spatial distribution of SAF skyrmions, their higher drift velocity leads to narrower arrival-time distributions compared with FM skyrmions. Combining first-passage-time theory with the diffusion and drift parameters obtained from the stochastic Thiele theory, we established an analytical dependence of the relative spatial and temporal spreading on $\kappa$. The same first-passage framework also provides a route to probabilistic operation, where the probability of detecting a skyrmion during a current pulse is controlled by the interplay between drift, stochastic spreading, and pulse duration. 

These results highlight the potential of SAF skyrmions for controlling stochastic transport and exploring probabilistic and unconventional computing applications.

\emph{Acknowledgments}. The authors acknowledge support from the BMFTR project 01DK24006 PLASMA-SPIN-ENERGY. AVH and MIB also acknowledge the National Research Foundation of Ukraine, Project No. 2025.07/0086 (Excellent Science in Ukraine 2026–2028).
\bibliography{Stochastic}

\end{document}


\title{Supplementary Material: Enhanced Odd Diffusion in Synthetic Antiferromagnets}

\author{Anton V. Hlushchenko}
\email{glushchenko.ant@gmail.com}
\affiliation{National Science Center ``Kharkiv Institute of Physics and Technology'', 61108 Kharkiv, Ukraine}

\author{Erik Kalz}
\email{erik.kalz@uni-potsdam.de}
\affiliation{Institute for Physics and Astronomy, University of Potsdam, 14469  Potsdam, Germany}

\author{Mykhailo I. Bratchenko}
\email{bratchenko.misha@gmail.com}
\affiliation{National Science Center ``Kharkiv Institute of Physics and Technology'', 61108 Kharkiv, Ukraine}

\author{Samudrajit Thapa}
\email{s.thapa@iitg.ac.in}
\affiliation{Department of Physics, Indian Institute of Technology Guwahati, Guwahati 781039, Assam, India}
\affiliation{Asia Pacific Centre for Theoretical Physics, Pohang 37673, Republic of Korea}

\author{Levan Chotorlishvili}
\email{l.chotorlish@prz.edu.pl}
\affiliation{Department of Physics and Medical Engineering, Rzeszow University of Technology, 35-959 Rzeszow Poland}

\author{Stuart~S.~P.~Parkin}
\email{parkin@mpi-halle.mpg.de}
\affiliation{Max Planck Institute of Microstructure Physics, 06120 Halle, Germany}

\author{Aleksei V. Chechkin}
 \email{achechkin@mpi-halle.mpg.de}
 \affiliation{National Science Center ``Kharkiv Institute of Physics and Technology'', 61108 Kharkiv, Ukraine}
 \affiliation{Asia Pacific Centre for Theoretical Physics, Pohang 37673, Republic of Korea}
 \affiliation{Max Planck Institute of Microstructure Physics, 06120 Halle, Germany}
\affiliation{Faculty of Pure and Applied Mathematics, Wroc{\l}aw University of Science and Technology, 50-370 Wroc{\l}aw, Poland}

\date{\today}

\maketitle
In this Supplementary Material, we provide the analytical and simulation 
background for the relations and figures shown in the main manuscript. 

\tableofcontents

\section{Single skyrmion. Deriving a ``massive'' Thiele equation}
\label{sec:deriving_Thiele_equation}

In this section, we derive a generalized stochastic
Thiele equation describing the dynamics of massive skyrmions
in ferromagnetic thin films.
Starting from the stochastic Landau-Lifshitz-Gilbert equation,
we employ a collective-coordinate approach with a
velocity-dependent traveling-wave Ansatz,
which allows us to incorporate inertial effects originating
from dynamical deformations of the magnetic texture.
We then specialize the resulting equation
to the case of axially symmetric N\'eel skyrmions
in two-dimensional ferromagnetic films.

\subsection{Stochastic Landau-Lifshitz-Gilbert equation}
We start from the stochastic Landau-Lifshitz-Gilbert equation
\begin{equation}
\begin{aligned}
\frac{\partial \mathbf{m}}{\partial t}
&=
-\gamma \,
\mathbf{m}\times
\left(
\mathbf{H}_{\mathrm{eff}}
+
\delta\mathbf h
\right)
+
\alpha\,
\mathbf{m}\times
\frac{\partial\mathbf m}{\partial t}
+
\mathbf T_{\mathrm{SOT}},
\\
\mathbf H_{\mathrm{eff}}
&=
\frac{2A_{\mathrm{ex}}}{\mu_0M_s}\nabla^2\mathbf m
+
\frac{2K_u}{\mu_0M_s}
m_z\mathbf e_z
\\
&\quad
+
\frac{2D}{\mu_0M_s}
\left[
\nabla m_z
-
(\nabla\cdot\mathbf m)\mathbf e_z
\right],
\\
\mathbf T_{\mathrm{SOT}}
&=
-
\frac{\gamma\hbar PJ}
{2eM_s\Delta_f}
\left[
\mathbf m\times
(
\mathbf m\times\mathbf p
)
-
\beta\,
\mathbf m\times\mathbf p
\right].
\end{aligned}
\end{equation}

Here, $\mathbf m$ denotes the unit magnetization vector,
$\gamma$ is the gyromagnetic ratio,
and $\alpha$ is the Gilbert damping constant.
The parameters $A_{\mathrm{ex}}$, $K_u$, and $D_\text{DMI}$
represent the exchange stiffness,
perpendicular magnetic anisotropy,
and interfacial Dzyaloshinskii-Moriya interaction constants,
respectively.
Furthermore,
$M_s$ is the saturation magnetization,
$\mu_0$ is the vacuum permeability,
and $\mathbf e_z$ is the unit vector normal to the film plane.

The spin-orbit torque $\mathbf T_{\mathrm{SOT}}$ depends on the spin polarization $P$,
current density $J$,
reduced Planck constant $\hbar$,
elementary charge $e$,
and film thickness $\Delta_f$.
The vector
\begin{equation}
\mathbf p
=
(\cos\psi,\sin\psi,0)
\end{equation}
defines the spin-polarization direction,
while $\beta$ characterizes the field-like torque contribution.
The stochastic magnetic field $\delta\mathbf h$
describes thermal fluctuations.

\subsection{Generalized Thiele equation}

To describe the skyrmion dynamics beyond the rigid-texture approximation,
we employ a generalized traveling-wave Ansatz \cite{Kamppeter_PRB_1999}
\begin{equation}
\mathbf m
=
\mathbf m(\mathbf x-\mathbf r(t),\dot{\mathbf r}(t)),
\end{equation}
which allows the magnetic texture to depend explicitly on its velocity.
Using translational invariance,
\begin{equation}
\frac{\partial\mathbf m}{\partial r_i}
=
-\nabla_i\mathbf m,
\end{equation}
the time derivative of the magnetization becomes
\begin{equation}
\partial_t\mathbf m
=
-\nabla_i\mathbf m\,\dot r_i
+
\frac{\partial\mathbf m}
{\partial\dot r_i}
\,\ddot r_i .
\end{equation}

The first term describes rigid translation of the texture,
while the second term accounts for velocity-dependent deformations
and gives rise to inertial effects.

Substituting this expression into the stochastic LLG equation
and following the standard Thiele projection procedure \cite{Thiele_PRL_1973,Kamppeter_PRB_1999},
we multiply the equation by
\begin{equation}
\frac{M_s}{\gamma}
\,
\mathbf m\cdot
\left[
\nabla_i\mathbf m\times(\ldots)
\right],
\end{equation}
and integrate over space.

\vspace{0.3em}
\noindent
The gyrotropic contribution becomes
\begin{align}
F_i^{(G)}
&=
\frac{M_s}{\gamma}
\int
\mathbf m\cdot
\left(
\nabla_i\mathbf m
\times
\partial_t\mathbf m
\right)
d\mathbf x
\\
&=
G_{ij}\dot r_j
+
M_{ij}^{(G)}\ddot r_j ,
\end{align}
where
\begin{equation}
G_{ij}
=
-
\frac{M_s}{\gamma}
\int
\mathbf m\cdot
\left(
\nabla_i\mathbf m
\times
\nabla_j\mathbf m
\right)
d\mathbf x
\end{equation}
is the gyrotropic tensor and
\begin{equation}
M_{ij}^{(G)}
=
\frac{M_s}{\gamma}
\int
\mathbf m\cdot
\left(
\nabla_i\mathbf m
\times
\frac{\partial\mathbf m}
{\partial\dot r_j}
\right)
d\mathbf x
\end{equation}
defines the gyrotropic contribution to the effective mass tensor.

The dissipative contribution takes the form
\begin{align}
F_i^{(D)}
&=
\frac{\alpha M_s}{\gamma}
\int
(\nabla_i\mathbf m)
\cdot
\partial_t\mathbf m
\,d\mathbf x
\\
&=
\alpha D_{ij}\dot r_j
+
\alpha\Gamma_{ij}\ddot r_j ,
\end{align}
where
\begin{equation}
D_{ij}
=
\frac{M_s}{\gamma}
\int
(\nabla_i\mathbf m)
\cdot
(\nabla_j\mathbf m)
\,d\mathbf x
\end{equation}
is the dissipative tensor and
\begin{equation}
\Gamma_{ij}
=
\frac{M_s}{\gamma}
\int
(\nabla_i\mathbf m)
\cdot
\frac{\partial\mathbf m}
{\partial\dot r_j}
\,d\mathbf x
\end{equation}
describes the dissipative contribution to the effective inertia.

The effective magnetic field produces the force
\begin{equation}
F_i^{(\mathrm{eff})}
=
M_s
\int
(\nabla_i\mathbf m)
\cdot
\mathbf H_{\mathrm{eff}}
\,d\mathbf x,
\end{equation}
while thermal fluctuations generate the stochastic force
\begin{equation}
F_i^{(\delta h)}
=
M_s
\int
(\nabla_i\mathbf m)
\cdot
\delta\mathbf h
\,d\mathbf x.
\end{equation}

The spin-orbit torque contribution is given by
\begin{equation}
F_i^{(\mathrm{SOT})}
=
-
\frac{M_s}{\gamma}
\int
\mathbf m\cdot
\left(
\nabla_i\mathbf m
\times
\mathbf T_{\mathrm{SOT}}
\right)
d\mathbf x.
\end{equation}

Combining all contributions, we obtain the generalized stochastic
Thiele equation
\begin{equation}
\hat{\mathcal M}\cdot\ddot{\mathbf r}
+
(
\hat G
+
\alpha\hat D
)
\cdot
\dot{\mathbf r}
+
\mathbf F_{\mathrm{eff}}
+
\mathbf F_{\mathrm{SOT}}
+
\mathbf F_{\delta h}
=
0,
\end{equation}
where the effective mass tensor is defined as 
\begin{equation}
\mathcal M_{ij}
=
M_{ij}^{(G)}
+
\alpha\Gamma_{ij}.
\end{equation}

The gyrotropic tensor $G_{ij}$ and dissipative tensor $D_{ij}$
have dimensions of viscous momentum transfer
$[\mathrm{kg\,s^{-1}}]$,
while the effective mass tensor $\mathcal M_{ij}$
has dimensions of mass $[\mathrm{kg}]$.

\subsection{Two-dimensional skyrmion dynamics}

For skyrmions in ferromagnetic thin films,
the dynamics is effectively two-dimensional.
The topological properties of skyrmions are characterized
by the topological charge $Q$,
vorticity $Q_v$,
and helicity $Q_h$
\cite{Zhang_2020}.
In the present work, we restrict ourselves to interfacial DMI
stabilizing axially symmetric N\'eel-type skyrmions
with $(Q,Q_v,Q_h)=(1,1,0)$.
Assuming rotational symmetry in the film plane
\cite{Kuchkin_PhysRevB_2021},
the gyrotropic and dissipative tensors reduce to
\begin{equation}
\hat G = G\hat \varepsilon,
\qquad
\hat D = D\hat I,
\label{eq:2d_skymrion_tensors}
\end{equation}
where $\hat I$ is the identity matrix and
$\hat \varepsilon$ is the antisymmetric matrix associated
with the gyrotropic term.
The effective mass tensor takes the analogous form
\begin{equation}
\hat{\mathcal M}
=
\mathcal M_s\hat I
+
\mathcal M_a\hat \varepsilon,
\end{equation}
where $\mathcal M_s$ and $\mathcal M_a$ describe the symmetric
and antisymmetric contributions, respectively.

The Thiele equation then takes the compact form
\begin{equation}
\label{eq:inertial_thiele}
\hat{\mathcal M}\ddot{\mathbf r}
+
\hat\Gamma\dot{\mathbf r}
+
\mathbf F
+
\mathbf F_{\delta h}
=
0,
\end{equation}
where the sign convention for the gyrotropic contribution depends
on the chosen topological and polarization conventions.
The deterministic force is given by
\begin{equation}
\mathbf F
=
\mathbf F_{\mathrm{eff}}
+
\mathbf F_{\mathrm{SOT}},
\end{equation}
and describes the driving responsible
for the skyrmion drift motion.
The friction tensor is given by
\begin{equation}
\hat\Gamma
=
\alpha D\hat I
+
G\hat \varepsilon,
\end{equation}
while the mass tensor takes the form
\begin{equation}
\hat{\mathcal M}
=
\mathcal M_s\hat I
+
\mathcal M_a\hat \varepsilon.
\label{eq:Gamma}
\end{equation}
Thus, both the friction and mass tensors have the general form
$a\hat I+b\hat \varepsilon$, with the first term representing the
symmetric contribution and the second term the antisymmetric
contribution.

\section{Single skyrmion. Overdamping a ``massive'' Thiele equation}
\label{sec:overdamping_Thiele_equation}

The overdamped limit of stochastic dynamical systems with velocity-dependent forces and nontrivial friction tensors has been addressed in a number of studies~\cite{hottovy2015smoluchowski,volpe2016effective,chun2018emergence}. In this Section, we derive the overdamped limit of the inertial Thiele equation~\eqref{eq:inertial_thiele}, building on the approach of Chun et al.~\cite{chun2018emergence}, which highlights the subtle aspects of overdamping systems with velocity-dependent forces, such as the gyroscopic force, and the resulting noise structure.

\subsection{Formal solution and noise structure}

Writing $\mathbf{v} = \dot{\mathbf{r}}$, Eq.~\eqref{eq:inertial_thiele} becomes $\hat{\mathcal M}\dot{\mathbf{v}}
= -\hat{\Gamma}\mathbf{v} + \mathbf{F} + \mathbf{F}_{\delta h}$, which has the formal solution
\begin{equation}
  \mathbf{v}(t) = \int_0^t\mathrm{d}u\ \hat{\mathcal M}^{-1}
    \mathrm{e}^{-\hat{\Lambda}(t - u)}
    \left[\mathbf{F}(u) + \mathbf{F}_{\delta h}(u)\right],
  \label{eq:formal_v}
\end{equation}
where $\hat{\Lambda} \equiv \hat{\mathcal M}^{-1}\hat{\Gamma}$. Since $\hat{\mathcal M}$ and $\hat{\Gamma}$ belong to the same algebra $\{a\hat I + b\hat{\varepsilon}\}$, they commute and we find
\begin{subequations}
\begin{align}
  \hat{\Lambda} &= \Gamma_\mathrm{eff}\hat I
    - \omega_\mathrm{eff}\hat{\varepsilon}, \\
  \Gamma_\mathrm{eff} &= \frac{\mathcal{M}_s\alpha D
    + \mathcal{M}_a G}{\mathcal{M}_s^2 + \mathcal{M}_a^2}, \\
  \omega_\mathrm{eff} &= \frac{\mathcal{M}_s G
    - \mathcal{M}_a\,\alpha D}{\mathcal{M}_s^2 + \mathcal{M}_a^2},
\end{align}
\end{subequations}
such that the matrix exponential in the kernel of Eq.~\eqref{eq:formal_v}
takes the explicit form
$\exp(-\hat{\Lambda} t)
=
\exp(-\Gamma_\mathrm{eff} t)
\left(
\cos(\omega_\mathrm{eff} t)\hat I
+
\sin(\omega_\mathrm{eff} t)\hat{\varepsilon}
\right)$,
describing damped oscillations. Note that we have set
$\mathbf{v}(0)=0$ in Eq.~\eqref{eq:formal_v} as the associated transient
$\exp(-\hat{\Lambda}t)\mathbf{v}(0)$ is negligible for
$t \gg \Gamma_\mathrm{eff}^{-1}$. The integral for the deterministic
force, thus, can be evaluated directly as
\begin{equation}
  \int_0^t\mathrm{d}u\ \hat{\mathcal M}^{-1}
    \mathrm{e}^{-\hat{\Lambda}(t - u)} \mathbf{F}(u) = \hat{\Gamma}^{-1} \left(\hat{I} - \mathrm{e}^{-\hat{\Lambda}t}\right)\mathbf{F}(t).
  \label{eq:formal_v_kernel}
\end{equation}
The underdamped noise process at the position level does, however, not follow that straightforwardly. Formally it is given by $\boldsymbol{\eta}_m(t) = \int_0^t\mathrm{d}u\ \hat{\mathcal M}^{-1}\exp(-\hat{\Lambda}(t - u))\mathbf{F}_{\delta h}(u)$, with correlation matrix
\begin{align}
\hat C_{\mathcal{M}}(t,s) &= \langle \boldsymbol{\eta}(t) \otimes\boldsymbol{\eta}^\mathrm{T}(s) \rangle \nonumber \\
  &= 2\alpha Dk_\mathrm{B}T\,
    \hat{\mathcal M}^{-1}\int_0^{\min(t,s)}\mathrm{d}u\ 
      \mathrm{e}^{-\hat{\Lambda}(t- u)} \nonumber \\ &\qquad\qquad\qquad\qquad
      \otimes \mathrm{e}^{-\hat{\Lambda}^\mathrm{T}(s - u)}(\hat{\mathcal M}^{-1})^{\mathrm{T}}.
  \label{eq:Cm_generic}
\end{align}
We evaluate the integral for $t > s$ (the case $s > t$
will follow by time-reversal symmetry below). Recalling that all $\{\hat{\Gamma}, \hat{\mathcal M}, \hat{\Lambda}\}$ belong to the same commutative algebra we find by direct integration
\begin{equation}
  \hat C_\mathcal{M}(t, s)
  = \frac{\alpha Dk_\mathrm{B}T}{\Gamma_\mathrm{eff}(\mathcal{M}_s^2+\mathcal{M}_a^2)}
    \left(1 - \mathrm{e}^{-2\Gamma_\mathrm{eff}s}\right)\,
    \hat{\mathcal M}^{-1}\,
    \mathrm{e}^{-\hat{\Lambda}(t - s)}.
  \label{eq:Cm_t1t2}
\end{equation}

In the stationary regime $t, s \to \infty$ with the lag $u = t - s$
held fixed, the factor $1 - \exp(-2\Gamma_\mathrm{eff}s)\to 1$ and
the correlator depends only on $u$. To find the stationary variance
$\hat{\Sigma}_\mathcal{M} = \hat{C}_\mathcal{M}(u=0)$, we solve the
associated Lyapunov equation
$\hat{\Lambda}\hat{\Sigma}_\mathcal{M}
+ \hat{\Sigma}_\mathcal{M}\hat{\Lambda}^\mathrm{T}
= \hat{D}_v$,
where the diffusion matrix of the velocity noise
$\hat{\mathcal M}^{-1}\mathbf{F}_{\delta h}$ is
$\hat{D}_v = 2\alpha Dk_\mathrm{B}T
\hat{\mathcal M}^{-1}\hat{\mathcal M}^{-T}
= 2\alpha Dk_\mathrm{B}T/(\mathcal{M}_s^2+\mathcal{M}_a^2)\, \hat{I}$.
Assuming that also $\hat{\Sigma}_\mathcal{M}$ belongs to the same
algebra, we can expand both sides of the Lyapunov equation in the
basis $\{\hat{I},\hat{\varepsilon}\}$ and explicitly find
\begin{equation}
  \hat{\Sigma}_\mathcal{M}
  = \frac{\alpha D\,k_\mathrm{B}T}
           {\mathcal{M}_s\,\alpha D + \mathcal{M}_a\,G} \hat{I}.
  \label{eq:Sigma_v}
\end{equation}
Therefore, $\hat{\Sigma}_\mathcal{M}$ commutes with every
element of the algebra, and the stationary correlator takes the form
\begin{equation}
  \hat{C}_\mathcal{M}(u) =
  \begin{cases}
    \hat{\Sigma}_\mathcal{M}\, \mathrm{e}^{-\hat{\Lambda} u}, & u \geq 0 \\
    \hat{\Sigma}_\mathcal{M}\, \mathrm{e}^{-\hat{\Lambda}^\mathrm{T}|u|}, & u < 0.
  \end{cases}
  \label{eq:Cm_stationary}
\end{equation}
Further, since $\hat{\Sigma}_\mathcal{M}\propto\hat{I}$, and
$\exp(-\hat{\Lambda} u) \propto
\exp(-\Gamma_\mathrm{eff}|u|)
\left(\cos(\omega_\mathrm{eff}u)\hat{I}
+\sin(\omega_\mathrm{eff}u)\hat{\varepsilon}\right)$,
we find that the correlator obeys the symmetry
\begin{equation}
  \hat{C}_\mathcal{M}(u)^\mathrm{T}
  = \hat{C}_\mathcal{M}(-u), \quad u > 0.
  \label{eq:symmetry_derived}
\end{equation}

\subsection{The overdamped limit}

We are interested in the overdamped (long-time) limit of the governing equation~\eqref{eq:formal_v}, where inertial effects have decayed and $t \gg \tau_m$. Here, $\tau_m$ is the inertial time-scale, which can be constructed by writing $\hat{\mathcal M} = \mu\tilde{\hat{\mathcal M}}$ and $\hat{\Gamma} = \alpha D \tilde{\hat{\Gamma}}$ with $\tilde{\hat{\mathcal M}}, \tilde{\hat{\Gamma}}$ of order unity and $\tau_m = \mu/(\alpha D) \to 0$.
Then $\hat{\Lambda} = \tau_m^{-1}\tilde{\hat{\mathcal M}}^{-1}
\tilde{\hat{\Gamma}}$ diverges and the exponential in
$\hat{C}_\mathcal{M}(u)$ collapses to a singular distribution.
For any smooth test function $h(u)$ whose characteristic time
scale $\tau$ satisfies $\tau_m/\sqrt{(\alpha D)^2+G^2}
\ll \tau$, one obtains (using the standard Laplace argument)
\begin{equation}
  \lim_{\tau_m\to 0}
    \int_0^\infty h(u) \hat{C}_\mathcal{M}(u)\,du
  = h(0)\,\hat{\Sigma}_\mathcal{M}\,\hat{\Lambda}^{-1}.
  \label{eq:low_mass_limit}
\end{equation}
Now $\hat{\Lambda}^{-1} = \tau_m\tilde{\hat{\Gamma}}^{-1}\tilde{\hat{\mathcal M}}$, while
$\hat{\Sigma}_\mathcal{M} \propto \hat{I}/\mu$
from~\eqref{eq:Sigma_v}, so that the factors of $\mu$ cancel and
\begin{equation}
  \hat{\Sigma}_\mathcal{M}\,\hat{\Lambda}^{-1}
  = \frac{k_\mathrm{B}T}
         {\tilde{\mathcal{M}}_s\alpha D+\tilde{\mathcal{M}}_aG}\,
    \tilde{\hat{\Gamma}}^{-1}\tilde{\hat{\mathcal M}} \equiv \hat{\mathcal D},
  \label{eq:limit_product}
\end{equation}
which defines the \textit{odd diffusion} tensor \cite{hargus2021odd, kalz2022collisions, kalz2024oscillatory} as $\hat{\mathcal D} = D_s \hat{I} + D_o \hat{\varepsilon}$.
For the physically most relevant case of a purely scalar (so-called D{\"o}ring)
mass, $\tilde{\mathcal{M}}_a = 0$, Eq.~\eqref{eq:limit_product}
simplifies immediately to $k_\mathrm{B}T\hat{\Gamma}^{-1}$,
and the mass drops out completely. When $\tilde{\mathcal{M}}_a \neq 0$, we can still 
write~Eq.~\eqref{eq:limit_product} in the
$\{\hat{I},\hat{\varepsilon}\}$ basis as
\begin{equation}
  \hat{\mathcal D}
  = \frac{\alpha D\, k_\mathrm{B}T}
         {(\alpha D)^2+G^2}\left(\hat{I}
    + \frac{\tilde{\mathcal{M}}_a\alpha D-\tilde{\mathcal{M}}_sG}{\tilde{\mathcal{M}}_s\alpha D+\tilde{\mathcal{M}}_aG} \hat{\varepsilon}\right),
  \label{eq:Deff_Ma}
\end{equation}
showing that the symmetric diffusion coefficient $D_s
= \alpha Dk_\mathrm{B}T/[(\alpha D)^2+G^2]$
is independent of both $\tilde{\mathcal{M}}_s$ and $\tilde{\mathcal{M}}_a$, while
the odd diffusion coefficient $D_o$ acquires a gyromass correction
proportional to $\tilde{\mathcal{M}}_a$. In what follows we restrict
to $\mathcal{M}_a = 0$, so that the overdamped position equation
takes the form stated in the main text with diffusion
tensor $\hat{\mathcal D} = k_\mathrm{B}T\hat{\Gamma}^{-1}$, independent on the D{\"o}ring mass. The two limiting half-axis integrals then read
\begin{align}
  \lim_{\mathcal{M}_s\to 0}\int_0^\infty\mathrm{d}u\ h(u) \hat{C}_\mathcal{M}(u)
    &= h(0)k_\mathrm{B}T \hat{\Gamma}^{-1}, \\
  \lim_{\mathcal{M}_s\to 0}\int_{-\infty}^0\mathrm{d}u\ h(u) \hat{C}_\mathcal{M}(u)
    &= h(0)k_\mathrm{B}T (\hat{\Gamma}^{-1})^\mathrm{T},
  \label{eq:limits_both}
\end{align}
with the second equality following from the (extended) time-reversal symmetry of the correlator in Eq.~\eqref{eq:symmetry_derived}.
The position-level noise, therefore, has the non-white correlator
\begin{equation}
  \langle \boldsymbol{\eta}(t)\otimes \boldsymbol{\eta}^\mathrm{T}(s) \rangle
  = k_\mathrm{B}T\left(\hat{\Gamma}^{-1}\,\delta_+(t-s)
    + (\hat{\Gamma}^{-1})^\mathrm{T}\,\delta_-(t-s)\right),
  \label{eq:eta_corr_final}
\end{equation}
where $\delta_\pm$ are the one-sided Dirac distributions satisfying
$\int_0^\infty\mathrm{d}u\ \delta_+(u) = \int_{-\infty}^0\mathrm{d}u\ \delta_-(u) = 1$ and the other half-axis integrals vanishing.

\subsection{Odd diffusion of a single skyrmion}

The overdamped version of~Eq.\eqref{eq:inertial_thiele} thus has the form
\begin{equation}
\dot{\mathbf{r}}(t) = \boldsymbol{\Gamma}^{-1} \mathbf{F}(\mathbf{r}(t)) + \boldsymbol{\xi}(t),
\label{eq:correct_Thiele}
\end{equation}
where $\boldsymbol{\Gamma}$ is the antisymmetric friction tensor of Eq.~\eqref{eq:Gamma} and the zero-mean Gaussian noise $\boldsymbol{\xi}(t)$ has the nonwhite correlator of Eq.~\eqref{eq:eta_corr_final}. The antisymmetric (odd) diffusion tensor that enters the noise is given by Eq.~\eqref{eq:Deff_Ma}, and in its simplified form of the D{\"o}ring skyrmion mass reads
\begin{equation}
    \mathbf{D} = \mathcal{D}_0 (\hat{I} + \kappa \hat{\varepsilon}),\quad \kappa= \frac{G}{\alpha D},
    \label{eq:odd_diffusion_tensor}
\end{equation}
where $\kappa$ is the odd diffusion coefficient that represents the ratio of the gyrotropic force to the dissipative force, and $\mathcal{D}_0$ in Eq.~\eqref{eq:odd_diffusion_tensor} is the standard skyrmion diffusion
coefficient recovered in the literature~\cite{Schutte_PRB_2014,Thiaville_2018}
\begin{equation}
    \mathcal{D}_0 = \frac{k_\mathrm{B}T\,\alpha D}{(\alpha D)^2 + G^2}
  = \frac{k_\mathrm{B}T/(\alpha D)}{1 + \kappa^2}.
  \label{eq:bare_diffusion_coefficient}
\end{equation}
We note that the naive procedure of setting $\mathbf{M} = 0$ yields the standard Thiele equation for a single skyrmion \cite{Thiaville_2018}.
That, however, recovers Eq.~\eqref{eq:correct_Thiele} with white noise, missing the antisymmetric structure of the noise correlation as in Eq.~\eqref{eq:eta_corr_final}. Because $\hat{\varepsilon}^\mathrm{T} = -\hat{\varepsilon}$, the antisymmetric part of the
diffusion tensor generates probability fluxes perpendicular to
density gradients (Hall fluxes) without contributing to the
mean-squared displacement, which is governed by $\mathcal{D}_0$ alone.
It does, however, become relevant for driven skyrmions~\cite{chun2018emergence} as we show below.

\section{SAF skyrmions. Basic stochastic Thiele equations.}
\label{sec:deriving_SAF_dyanmics}

We now extend the generalized Thiele approach
to synthetic antiferromagnetic (SAF) skyrmions.
The stochastic LLG equations for two antiferromagnetically
coupled ferromagnetic layers read
\begin{equation}
\begin{split}
\partial_t\mathbf m_k
&=
-\gamma
\mathbf m_k
\times
\left(
\mathbf H_{\mathrm{eff},k}
+
\mathbf H_{\mathrm{RKKY},k}
+
\delta\mathbf h_k
\right)
\\
&+
\alpha
\mathbf m_k\times
\partial_t\mathbf m_k
+
\mathbf T_{\mathrm{SOT},k},
\qquad
k=1,2.
\end{split}
\label{LLG_SAF_full}
\end{equation}

The interlayer coupling is introduced through the
RKKY interaction field
\begin{equation}
\mathbf H_{\mathrm{RKKY},k}
=
-
\frac{1}{M_s}
\frac{\delta E_{\mathrm{AF}}}
{\delta\mathbf m_k},
\end{equation}
where the antiferromagnetic interaction energy is given by
\cite{Panigrahy_PRB_2022}
\begin{equation}
E_{\mathrm{AF}}
=
J_{\mathrm{AF}}
\int
\left(
\mathbf m_1\cdot\mathbf m_2
+
1
\right)
d^2x.
\end{equation}

For a small relative displacement
\begin{equation}
\delta\mathbf r
=
\mathbf r_1-\mathbf r_2,
\end{equation}
and following the approach of Ref.~\cite{Panigrahy_PRB_2022},
we expand the magnetization profile as
\begin{equation}
\mathbf m_2(\mathbf x-\mathbf r_2)
\approx
-
\mathbf m_1(\mathbf x-\mathbf r_1)
-
\delta r_u\,\partial_u\mathbf m_1
-
\frac{1}{2}
\delta r_u\delta r_v
\,\partial_u\partial_v\mathbf m_1.
\end{equation}

Substituting this expansion into the interaction energy
and retaining the leading non-vanishing contribution,
we obtain
\begin{equation}
E_{\mathrm{AF}}
\approx
\frac{J_{\mathrm{AF}}}{2}
\delta r_u^2
\int
\left(
\partial_u\mathbf m_1
\right)^2
d^2x.
\end{equation}

Introducing the geometrical factor
\begin{equation}
d
=
\int
\left(
\partial_u\mathbf m_1
\right)^2
d^2x
=
\frac{D\gamma}{M_s\Delta_f},
\end{equation}
the interaction energy takes the harmonic form
\begin{equation}
E_{\mathrm{AF}}
\approx
\frac{J_{\mathrm{AF}}}{2}
d
\,
|\mathbf r_1-\mathbf r_2|^2.
\end{equation}

The corresponding RKKY coupling forces are
\begin{equation}
\label{eq:FRKKY1}
\mathbf F_{\mathrm{RKKY},1}
=
-
\nabla_{\mathbf r_1}
E_{\mathrm{AF}}
=
-
J_{\mathrm{AF}}d
(
\mathbf r_1-\mathbf r_2
),
\end{equation}
and
\begin{equation}
\label{eq:FRKKY2}
\mathbf F_{\mathrm{RKKY},2}
=
-
\nabla_{\mathbf r_2}
E_{\mathrm{AF}}
=
-
J_{\mathrm{AF}}d
(
\mathbf r_2-\mathbf r_1
).
\end{equation}

Following the derivation of the generalized massive Thiele equation
presented in Sec.~\ref{sec:deriving_Thiele_equation},
we project Eq.~(\ref{LLG_SAF_full})
onto the collective coordinates
and obtain two coupled generalized Thiele equations
\begin{equation}
\label{eq:coupled_underdamped_skymrion1}
\hat{\mathcal M}_1\ddot{\mathbf r}_1
+
\hat{\Gamma}_1\dot{\mathbf r}_1
+
\mathbf F_1
+
\mathbf F_{\delta h,1}
+
\mathbf F_{\mathrm{RKKY},1}
=
0,
\end{equation}
and
\begin{equation}
\label{eq:coupled_underdamped_skymrion2}
\hat{\mathcal M}_2\ddot{\mathbf r}_2
+
\hat{\Gamma}_2\dot{\mathbf r}_2
+
\mathbf F_2
+
\mathbf F_{\delta h,2}
+
\mathbf F_{\mathrm{RKKY},2}
=
0.
\end{equation}

Due to the opposite topological charges
of the two SAF layers,
the gyrotropic contributions have opposite signs,
leading to
\begin{equation}
\hat{\Gamma}_1
=
\alpha D\hat I
+
G\hat\varepsilon,
\qquad
\hat{\Gamma}_2
=
\alpha D\hat I
-
G\hat\varepsilon
=
\hat{\Gamma}_1^{\mathrm T}.
\end{equation}

Similarly, the mass tensors take the form
\begin{equation}
\hat{\mathcal M}_1
=
\mathcal M_s\hat I
+
\mathcal M_a\hat\varepsilon,
\qquad
\hat{\mathcal M}_2
=
\mathcal M_s\hat I
-
\mathcal M_a\hat\varepsilon
=
\hat{\mathcal M}_1^{\mathrm T}.
\end{equation}

\section{SAF skyrmion diffusion}
\label{sec:coupled_SAF_skymrions}

We now turn to the stochastic dynamics of coupled skyrmions
in a synthetic antiferromagnet and investigate their diffusion
in the overdamped regime. Starting from the coupled Thiele
equations derived above, we introduce the center-of-mass and
relative coordinates, which allow us to obtain an analytical
description of the coupled translational and internal dynamics
for a harmonic interlayer interaction. This approach is closely
related to the description of a Brownian dimer in the presence
of a magnetic field~\cite{Shinde2022RouseDimerMagnetic}.
In particular, we derive the full space-time covariance tensor,
including the transverse cross-correlations between the
center-of-mass and relative coordinates.

\subsection{Coupled stochastic Thiele equations}

In the SAF, the two ferromagnetic layers host skyrmions
with opposite topological charges, $Q_1=q$ and $Q_2=-q$,
leading to opposite gyrotropic coefficients,
$G_1=-G_2=G$. We further assume identical damping and
dissipation coefficients in both layers,
$\alpha_1=\alpha_2=\alpha$ and $D_1=D_2=D$.
The overdamped stochastic Thiele equations for the two
skyrmion centers $\mathbf r_1$ and $\mathbf r_2$ follow
from Eqs.~\eqref{eq:coupled_underdamped_skymrion1}
and~\eqref{eq:coupled_underdamped_skymrion2} by applying
the overdamping procedure described in
Sec.~\ref{sec:overdamping_Thiele_equation}:
\begin{align}
  \hat{\Gamma}_1 \dot{\mathbf r}_1(t)
  &=
  -k(\mathbf r_1-\mathbf r_2)
  +\boldsymbol{\xi}_1(t),
  \label{eq:thiele1}\\
  \hat{\Gamma}_2 \dot{\mathbf r}_2(t)
  &=
  -k(\mathbf r_2-\mathbf r_1)
  +\boldsymbol{\xi}_2(t),
  \label{eq:thiele2}
\end{align}
where $k=J_{\mathrm{AF}}d$ is the interlayer harmonic
coupling constant [see Appendix~\ref{sec:deriving_SAF_dyanmics},
Eqs.~\eqref{eq:FRKKY1} and~\eqref{eq:FRKKY2}].
The friction tensors are
\begin{equation}
  \hat{\Gamma}_1
  =
  \begin{pmatrix}
    \alpha D & -G\\
    G & \alpha D
  \end{pmatrix}
  =
  \hat{\Gamma}_2^{\mathrm T}.
  \label{eq:Gamma12}
\end{equation}
The corresponding diffusion tensors are
$\hat{\mathcal D}_i=k_{\mathrm B}T\hat{\Gamma}_i^{-1}$,
so that
$\hat{\mathcal D}_1=\hat{\mathcal D}_2^{\mathrm T}$.

The noise forces $\boldsymbol{\xi}_i$ are statistically
independent Gaussian processes with nontrivial temporal
correlations inherited from the overdamped limit derived in
Sec.~\ref{sec:overdamping_Thiele_equation}:
\begin{equation}
\begin{aligned}
  \left\langle
    \boldsymbol{\xi}_i(t)\otimes
    \boldsymbol{\xi}_j^{\mathrm T}(s)
  \right\rangle
  =
  k_{\mathrm B}T\,\delta_{ij}
  \Big[
    \hat{\Gamma}_i^{-1}\delta_+(t-s)
    +
    (\hat{\Gamma}_i^{-1})^{\mathrm T}\delta_-(t-s)
  \Big],
\end{aligned}
\label{eq:eta_corr_dimer}
\end{equation}
where $\delta_\pm$ are the one-sided Dirac distributions
and $i,j\in\{1,2\}$ label the layers.

The radial symmetry of the interlayer interaction motivates
a change of variables to the center-of-mass and bond
vectors,
\begin{equation}
  \mathbf R=\frac{\mathbf r_1+\mathbf r_2}{2},
  \qquad
  \mathbf r=\mathbf r_1-\mathbf r_2.
\end{equation}
Using Eqs.~\eqref{eq:thiele1} and~\eqref{eq:thiele2},
together with
$\hat{\Gamma}_1+\hat{\Gamma}_2=2\alpha D\hat I$
and
$\hat{\Gamma}_1-\hat{\Gamma}_2=2G\hat\varepsilon$,
we obtain
\begin{align}
  2\alpha D\,\dot{\mathbf R}(t)
  +G\hat\varepsilon\,\dot{\mathbf r}(t)
  &=
  \boldsymbol{\xi}_+(t),
  \label{eq:Rraw}\\
  2G\hat\varepsilon\,\dot{\mathbf R}(t)
  +\alpha D\,\dot{\mathbf r}(t)
  &=
  -2k\mathbf r(t)+\boldsymbol{\xi}_-(t),
  \label{eq:rraw}
\end{align}
where
$\boldsymbol{\xi}_+=\boldsymbol{\xi}_1+\boldsymbol{\xi}_2$
and
$\boldsymbol{\xi}_-=\boldsymbol{\xi}_1-\boldsymbol{\xi}_2$.

Although the individual layer noises have nontrivial
temporal correlations, the antisymmetric contributions
cancel in the correlations of these sum and difference
combinations. Consequently, $\boldsymbol{\xi}_+$ and
$\boldsymbol{\xi}_-$ are independent Gaussian white-noise
vectors with correlations
\begin{subequations}
\begin{align}
  \left\langle
    \boldsymbol{\xi}_+(t)\otimes
    \boldsymbol{\xi}_+^{\mathrm T}(s)
  \right\rangle
  &=
  \left\langle
    \boldsymbol{\xi}_-(t)\otimes
    \boldsymbol{\xi}_-^{\mathrm T}(s)
  \right\rangle
  =
  4k_{\mathrm B}T\,\alpha D\hat I\,\delta(t-s),
  \\
  \left\langle
    \boldsymbol{\xi}_+(t)\otimes
    \boldsymbol{\xi}_-^{\mathrm T}(s)
  \right\rangle
  &=\mathbf 0.
  \label{eq:mode_noise}
\end{align}
\end{subequations}
Thus, the opposite gyrotropic contributions cancel in the
noise correlations of the transformed coordinates, while
their coupling remains explicitly present in the deterministic
part of Eqs.~\eqref{eq:Rraw} and~\eqref{eq:rraw}.

The coupled system
\eqref{eq:Rraw}--\eqref{eq:rraw}
can be solved by eliminating $\dot{\mathbf R}$
and $\dot{\mathbf r}$, yielding
\begin{align}
  \dot{\mathbf R}(t)
  &=
  \frac{\alpha D}
  {2[(\alpha D)^2+G^2]}
  \left[
    \boldsymbol{\xi}_+(t)
    -\frac{G}{\alpha D}
      \hat\varepsilon\boldsymbol{\xi}_-(t)
    +\frac{2kG}{\alpha D}
      \hat\varepsilon\mathbf r(t)
  \right],
  \label{eq:Rdot}\\
  \dot{\mathbf r}(t)
  &=
  \frac{\alpha D}
  {(\alpha D)^2+G^2}
  \left[
    -\frac{G}{\alpha D}
      \hat\varepsilon\boldsymbol{\xi}_+(t)
    +\boldsymbol{\xi}_-(t)
    -2k\mathbf r(t)
  \right].
  \label{eq:rdot}
\end{align}

Introducing the dimensionless gyrotropic parameter
$\kappa=G/(\alpha D)$ and the gyrotropic relaxation
time
\begin{equation}
  \tau_\text{g}=
  \frac{(\alpha D)^2+G^2}{k\alpha D}
  =
  \frac{\alpha D}{k}(1+\kappa^2),
\end{equation}
we can rewrite the equations in terms of effective
noise vectors,
\begin{equation}
  \boldsymbol{\xi}^{\mathrm{eff}}
  =
  \boldsymbol{\xi}_-
  -\kappa\hat\varepsilon\boldsymbol{\xi}_+,
  \qquad
  \boldsymbol{\zeta}^{\mathrm{eff}}
  =
  \boldsymbol{\xi}_+
  -\kappa\hat\varepsilon\boldsymbol{\xi}_-.
\end{equation}

Since the equation for the relative coordinate
\eqref{eq:rdot} does not involve $\mathbf R$, it can be
solved independently. In Cartesian coordinates, the
system $(R_x,R_y,r_x,r_y)$ decomposes into two
independent pairs of coupled equations, $(R_x,r_y)$
and $(R_y,r_x)$:
\begin{align}
  \dot r_y
  &=
  -\frac{2}{\tau_\text{g}}r_y
  +\frac{\alpha D}{(\alpha D)^2+G^2}
    \xi_y^{\mathrm{eff}}(t),
  \label{eq:ry_OU}\\
  \dot R_x
  &=
  \frac{\kappa}{\tau_\text{g}}r_y
  +\frac{\alpha D}{2[(\alpha D)^2+G^2]}
    \zeta_x^{\mathrm{eff}}(t),
  \label{eq:Rx_driven}
\end{align}
and, symmetrically,
\begin{align}
  \dot r_x
  &=
  -\frac{2}{\tau_\text{g}}r_x
  +\frac{\alpha D}{(\alpha D)^2+G^2}
    \xi_x^{\mathrm{eff}}(t),
  \label{eq:rx_OU}\\
  \dot R_y
  &=
  -\frac{\kappa}{\tau_\text{g}}r_x
  +\frac{\alpha D}{2[(\alpha D)^2+G^2]}
    \zeta_y^{\mathrm{eff}}(t).
  \label{eq:Ry_driven}
\end{align}
The relative coordinates therefore obey independent
Ornstein--Uhlenbeck processes, while the center-of-mass
coordinates are driven by both the effective noise and
the corresponding transverse component of the relative
coordinate.

\subsection{Mean-squared displacement}
\label{sec:msd}

\begin{figure}
\centering
\includegraphics[width=8.9cm]{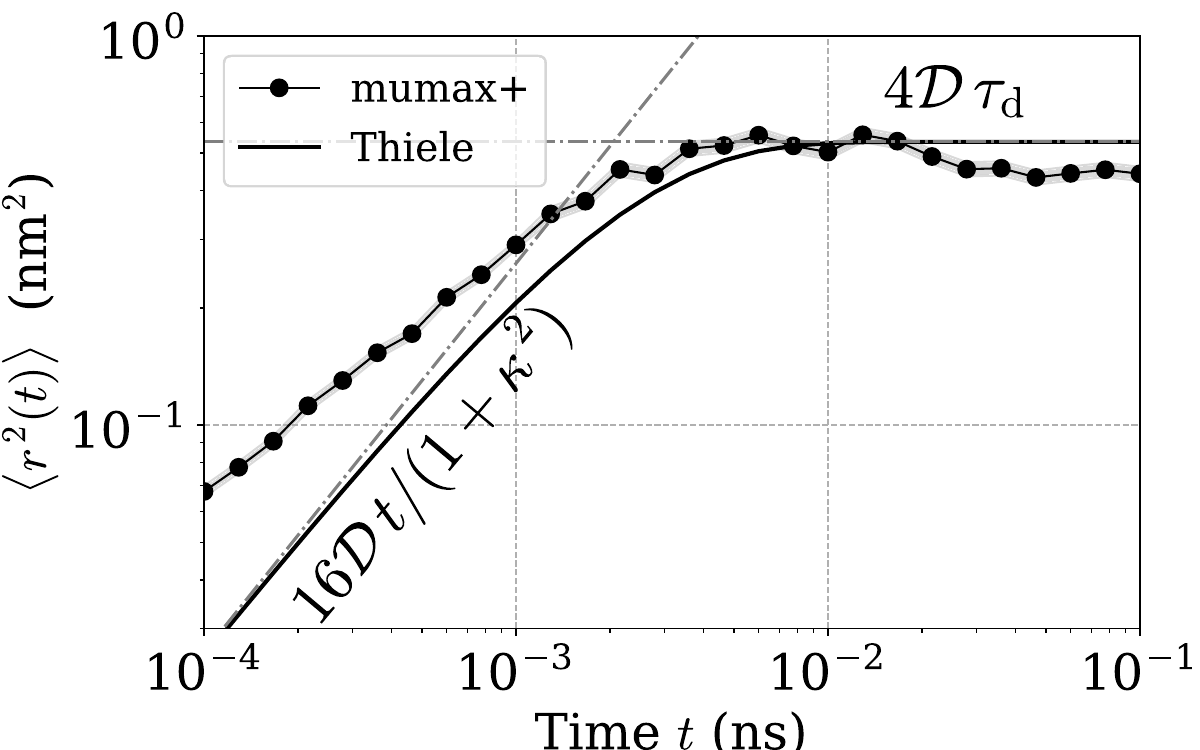}
\caption{\label{Fig1}
Mean-square displacement (MSD) of the bond vector
$\mathbf r=\mathbf r_1-\mathbf r_2$ for a coupled SAF skyrmion pair.
The MSD describes the internal dynamics of the pair and
saturates at its equilibrium value $2k_{\mathrm B}T/k$.
}
\end{figure}

\begin{figure*}
\centering
\includegraphics[width=8.9cm]{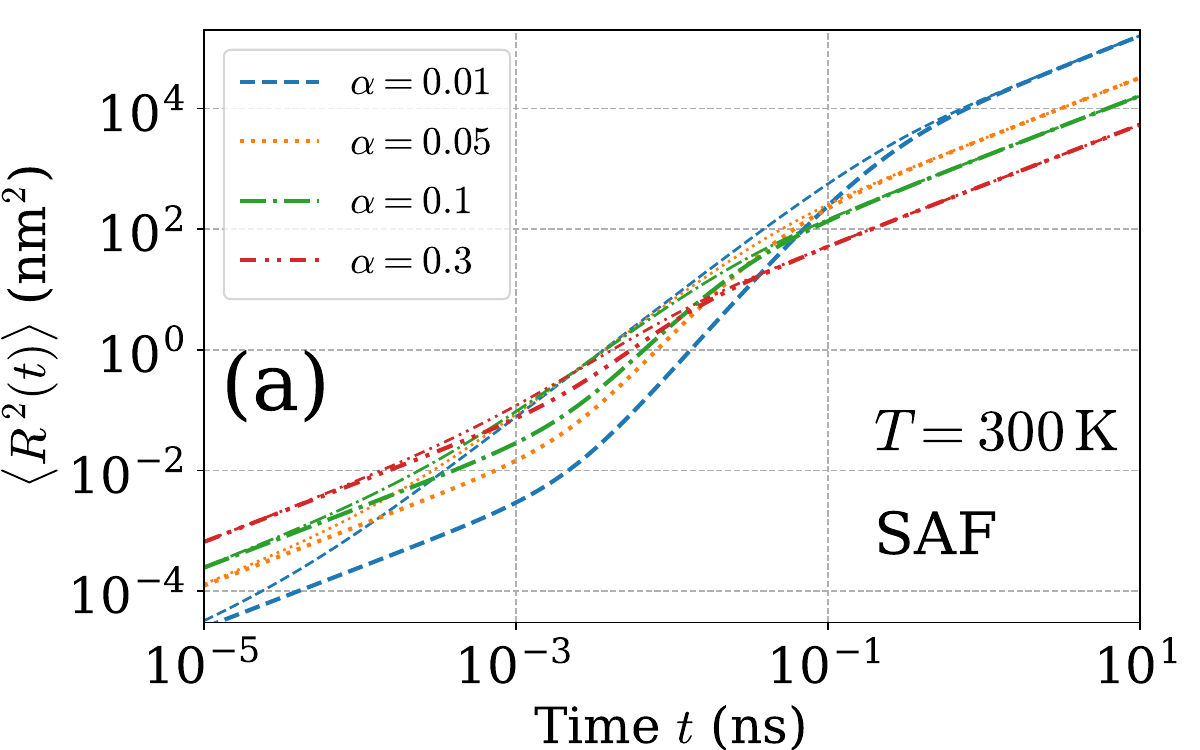}
\includegraphics[width=8.9cm]{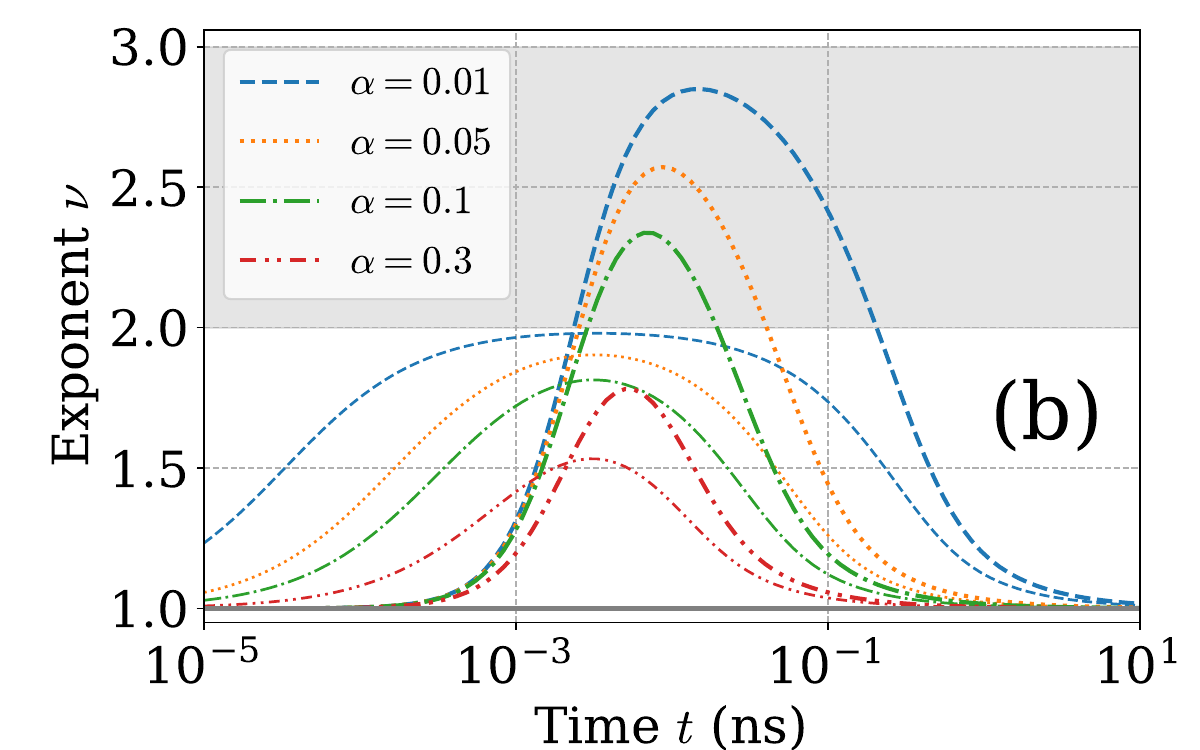}
\includegraphics[width=8.9cm]{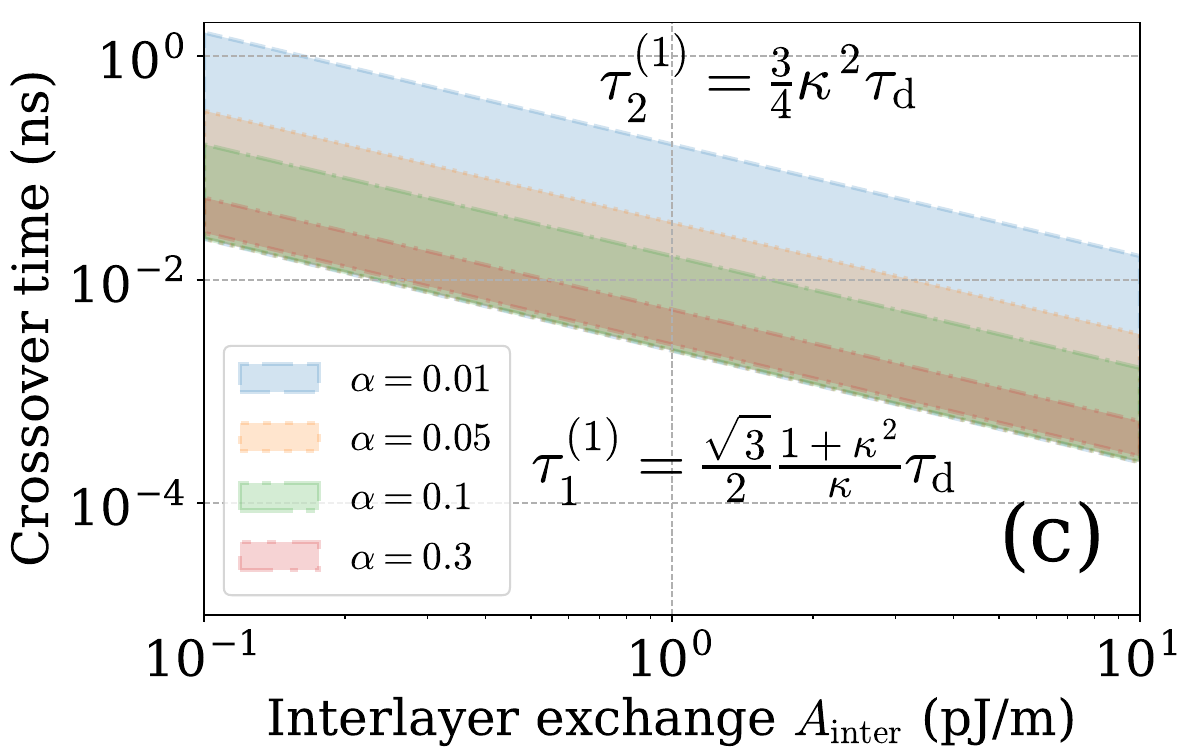}
\includegraphics[width=8.9cm]{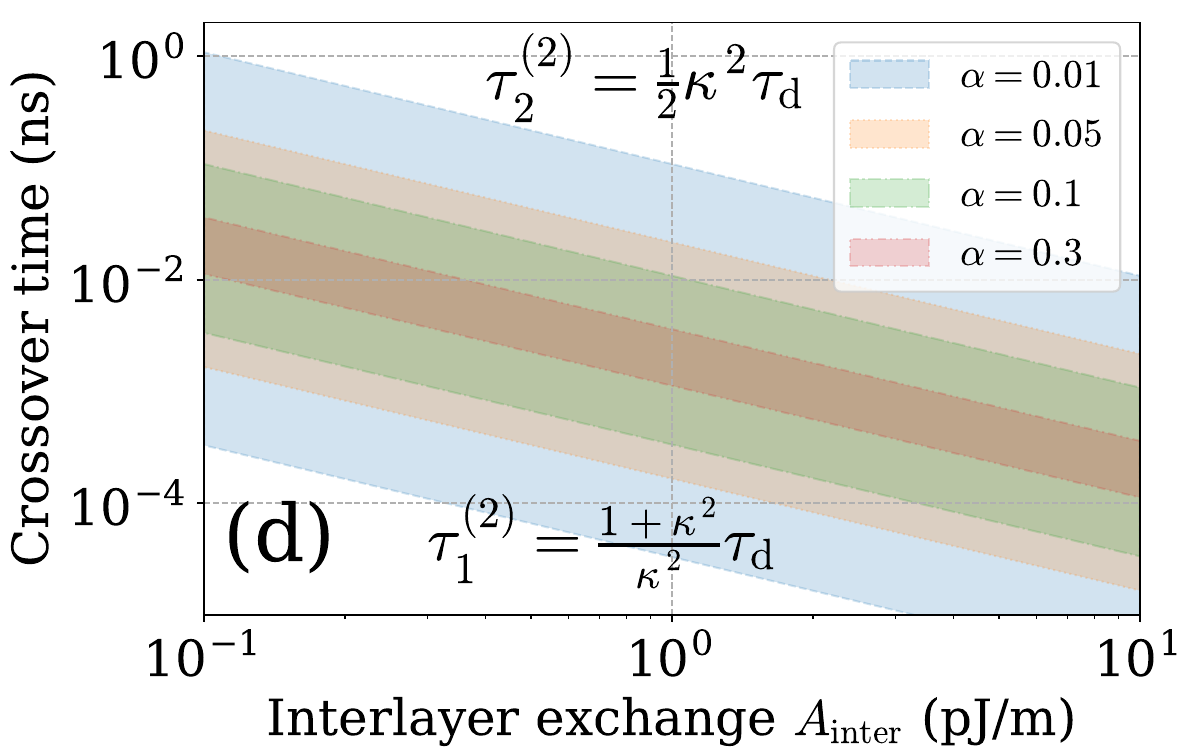}
\caption{\textbf{(a)} Mean-squared displacement (MSD) $\langle R^2(t) \rangle$ of the synthetic antiferromagnetic (SAF) skyrmion center-of-mass $\mathbf{R}$ as a function of time $t$ at $T = 300\text{ K}$ for various damping parameters $\alpha$, obtained from the stochastic Thiele theory with zero initial relative displacement. \textbf{(b)} Time evolution of the effective dynamical exponent $\nu$, illustrating the crossover in the temporal scaling of the center-of-mass MSD; the shaded region highlights the superballistic regime ($\nu > 2$). In both \textbf{(a)} and \textbf{(b)}, thin lines correspond to thermally equilibrated initial conditions. \textbf{(c), (d)} Crossover times $\tau_1$ (lower boundary) and $\tau_2$ (upper boundary) defining the anomalous scaling window as a function of the interlayer exchange stiffness $A_{\mathrm{inter}}$ for different $\alpha$ in the \textbf{(c)} zero-initial-displacement and \textbf{(d)} thermally equilibrated initial cases, where $\tau_{\mathrm{d}} = \alpha D / k$ is the intrinsic relaxation time.}
\label{ThieleMSDalpha}
\end{figure*}

The bond-vector equations~\eqref{eq:ry_OU} and
\eqref{eq:rx_OU} describe two decoupled Ornstein--Uhlenbeck
(OU) processes with relaxation rate $2/\tau_{\mathrm{g}}$. Their solution
yields the MSD of the relative coordinate,
\begin{equation}
  \langle \mathbf{r}^2(t)\rangle
  =
  \frac{2k_{\mathrm B}T}{k}
  \left(1-e^{-4t/\tau_{\mathrm{g}}}\right).
  \label{eq:rMSD_app}
\end{equation}
This quantity saturates at the equilibrium value
$2k_{\mathrm B}T/k$, consistent with equipartition, and is
independent of the gyrotropic parameter $\kappa$.

The temporal evolution of the bond-vector MSD is illustrated in
Fig.~\ref{Fig1}. Starting from zero, the MSD increases as the
relative coordinate relaxes toward its equilibrium distribution
and eventually saturates at $2k_{\mathrm B}T/k$.
The relaxation is governed by the characteristic timescale
$\tau_{\mathrm g}/4$ and is independent of the gyrotropic
parameter $\kappa$. This confirms that the gyrotropic coupling
affects the center-of-mass dynamics but does not alter the
equilibrium fluctuations of the bond vector.

The center-of-mass MSD follows by integrating
Eq.~\eqref{eq:Rx_driven}. Using the solution for $r_y$, we obtain
$\langle R_x^2(t)\rangle$; by symmetry,
$\langle R_y^2(t)\rangle=\langle R_x^2(t)\rangle$.
The resulting full MSD reads~\cite{Shinde2022RouseDimerMagnetic}
\begin{equation}
\begin{aligned}
  \langle \mathbf{R}^2(t)\rangle
  =4\mathcal{D}_0\tau_{\mathrm{d}}\Bigg[
    &\frac{\kappa^2}{4}
    \left(1-e^{-4t/\tau_{\mathrm{g}}}\right)\\
    &-\kappa^2
    \left(1-e^{-2t/\tau_{\mathrm{g}}}\right)
    +\frac{t}{\tau_{\mathrm{d}}}
  \Bigg].
  \label{eq:RMSD_app}
\end{aligned}
\end{equation}
where
\begin{equation}
  \mathcal{D}_0=\frac{k_{\mathrm B}T}{2\alpha D}
\end{equation}
is the bare diffusion coefficient associated with the dissipative
dynamics. The two characteristic correlation times are
\begin{equation}
  \tau_{\mathrm{d}}=\frac{\alpha D}{k},
  \qquad
  \tau_{\mathrm{g}}=(1+\kappa^2)\tau_{\mathrm{d}}
  =\frac{(\alpha D)^2+G^2}{\alpha D\,k}.
  \label{eq:timescales_app}
\end{equation}

At short times, $t\ll\tau_{\mathrm{g}}$, expansion of the exponentials in
Eq.~\eqref{eq:RMSD_app} gives
\begin{equation}
  \langle\mathbf{R}^2(t)\rangle
  \simeq
  \frac{4\mathcal{D}_0}{1+\kappa^2}\,t
  =4\mathcal{D}_{\mathrm{short}}t,
\end{equation}
where
\begin{equation}
  \mathcal{D}_{\mathrm{short}}
  =\frac{\mathcal{D}_0}{1+\kappa^2}
\end{equation}
is the short-time diffusion coefficient. Thus, the initial
diffusion of the center of mass is suppressed by the gyrotropic
coupling, with the suppression factor determined by $\kappa$.

At long times, $t\gg\tau_{\mathrm{g}}$, the exponential terms vanish and
the MSD approaches
\begin{equation}
  \langle\mathbf{R}^2(t)\rangle
  \simeq 4\mathcal{D}_0t
  =4\mathcal{D}_{\mathrm{long}}t,
\end{equation}
where
\begin{equation}
  \mathcal{D}_{\mathrm{long}}
  =\mathcal{D}_0
  =\frac{k_{\mathrm B}T}{2\alpha D}.
\end{equation}
Hence, the long-time diffusion coefficient is independent of
$\kappa$. The two asymptotic regimes are connected by a crossover
governed by the characteristic times $\tau_{\mathrm{d}}$ and $\tau_{\mathrm{g}}$, which set the dissipative and gyrotropically renormalized relaxation scales, respectively.

The positivity of the center-of-mass MSD can be established
analytically for all $t>0$. Introducing the dimensionless time
$x=t/\tau_{\mathrm{g}}$ and using
$\tau_{\mathrm{g}}=(1+\kappa^2)\tau_{\mathrm{d}}$, we define the expression in square
brackets in Eq.~\eqref{eq:RMSD_app} as
\begin{equation}
  F(x)=
  \frac{\kappa^2}{4}\left(1-e^{-4x}\right)
  -\kappa^2\left(1-e^{-2x}\right)
  +(1+\kappa^2)x.
\end{equation}
Since $F(0)=0$, it is sufficient to show that $F'(x)>0$ for
$x\geq0$. Differentiation gives
\begin{align}
  F'(x)
  &=1+\kappa^2-2\kappa^2e^{-2x}
    +\kappa^2e^{-4x} \nonumber\\
  &=1+\kappa^2\left(1-e^{-2x}\right)^2
    >0.
\end{align}
Therefore, $F(x)$ is strictly increasing for $x\geq0$ and
$F(x)>0$ for every $x>0$. Since
$\mathcal{D}_0>0$ and $\tau_{\mathrm{d}}>0$, we conclude that
\begin{equation}
      \langle\mathbf{R}^2(t)\rangle>0,
    \qquad t>0.
\end{equation}
Thus, the center-of-mass MSD remains positive throughout the
entire evolution, including the crossover between the short- and
long-time diffusive regimes.

\subsection{Effective dynamical exponent and the role of initial conditions}
\label{sec:effective_exponent}

To characterize the crossover between the short- and long-time
diffusive regimes, we introduce the effective dynamical exponent
\begin{equation}
  \nu(t)=
  \frac{d\ln\langle\mathbf{R}^2(t)\rangle}{d\ln t}
  =
  \frac{t}{\langle\mathbf{R}^2(t)\rangle}
  \frac{d\langle\mathbf{R}^2(t)\rangle}{dt}.
  \label{eq:nu_definition}
\end{equation}
Since the MSD exhibits linear growth at both short and long
times, the effective exponent approaches $\nu=1$ in both
limits. The transient regime between these two diffusive
asymptotes is therefore of particular interest, and its
temporal boundaries can be characterized by two crossover
timescales: $\tau_1$, marking the departure from short-time
diffusion into the anomalous transient regime, and $\tau_2$,
marking the relaxation back to normal long-time diffusion. We
distinguish between two limiting cases determined by the initial
state of the bond vector $\mathbf{r}$: (i) a deterministic
initial condition, in which the two skyrmions start at the
same position, and (ii) a thermalized initial condition, in
which the bond vector is initially distributed according to its
thermal equilibrium distribution.

\paragraph{Case 1: Deterministic initial condition.}

We first consider the initial condition $\mathbf{r}(0)=0$.
In this case, the internal coordinate initially deviates from
its thermal equilibrium distribution and undergoes relaxation
during the subsequent dynamics. The corresponding effective
dynamical exponent is
\begin{equation}
\begin{aligned}
  \nu_1(t)=
  \frac{
    \dfrac{t}{\tau_{\mathrm{d}}}
    \left[
      \dfrac{1}{1+\kappa^2}
      +\dfrac{\kappa^2}{1+\kappa^2}
      \left(1-e^{-2t/\tau_{\mathrm{g}}}\right)^2
    \right]
  }{
    \dfrac{\kappa^2}{4}
    \left(1-e^{-4t/\tau_{\mathrm{g}}}\right)
    -\kappa^2
    \left(1-e^{-2t/\tau_{\mathrm{g}}}\right)
    +\dfrac{t}{\tau_{\mathrm{d}}}
  }.
  \label{eq:nu_deterministic}
\end{aligned}
\end{equation}
Expanding the MSD at short and long times yields
$\langle\mathbf{R}^2(t)\rangle \simeq 4\mathcal{D}_0\tau_{\mathrm{d}} \left[\frac{t}{(1+\kappa^2)\tau_{\mathrm{d}}} + \frac{4\kappa^2}{3(1+\kappa^2)^3}\left(\frac{t}{\tau_{\mathrm{d}}}\right)^3\right]$ for $t \ll \tau_{\mathrm{g}}$ and $\langle\mathbf{R}^2(t)\rangle \simeq 4\mathcal{D}_0\tau_{\mathrm{d}} \left(\frac{t}{\tau_{\mathrm{d}}} - \frac{3}{4}\kappa^2\right)$ for $t \gg \tau_{\mathrm{g}}$. Balancing the leading-order diffusive term against the cubic transient growth at short times and against the constant offset at long times defines the lower and upper crossover times:
\begin{equation}
\begin{aligned}
  \tau_1^{(1)} &= \frac{\sqrt{3}}{2}\tau_{\mathrm{d}}\frac{1+\kappa^2}{\kappa}, \quad
  \tau_2^{(1)}= \frac{3}{4}\tau_{\mathrm{d}}\kappa^2.
\end{aligned}
\label{eq:crossover_deterministic}
\end{equation}
Notably, in the strong-gyrotropic regime ($\kappa \gg 1$), the onset time $\tau_1^{(1)}$ becomes independent of the Gilbert damping $\alpha$ and is governed solely by the conservative ratio $G/k$, whereas the upper relaxation boundary $\tau_2^{(1)}$ scales inversely with $\alpha$. Consequently, decreasing $\alpha$ broadens the anomalous scaling window $\tau_2^{(1)}/\tau_1^{(1)} \propto \kappa \propto \alpha^{-1}$.

The maximum of the effective exponent is defined as
$\nu_{\max}^{(1)}=\max_{t>0}\nu_1(t)$, with its position
denoted by $t_{\max}^{(1)}$. In the large-$\kappa$ limit,
their asymptotic behavior is
\begin{equation}
\begin{aligned}
  \nu_{\max}^{(1)}
  \simeq
  3-\frac{9}{2^{5/3}}\kappa^{-2/3},\quad
  t_{\max}^{(1)}
  \simeq
  2^{1/3}\tau_{\mathrm{d}}\kappa^{4/3}.
\end{aligned}
\label{eq:deterministic_maximum}
\end{equation}
Thus, for sufficiently large $\kappa$ ($\kappa > 3.97$), the
transient dynamics enters the superballistic regime ($\nu_1(t) > 2$) within the window $t \in \big[\sqrt{3/2}\,\tau_{\mathrm{d}}\kappa,\, \frac{2}{3}\tau_{\mathrm{d}}\kappa^2\big]$, with
\begin{equation}
  \lim_{\kappa\rightarrow\infty}\nu_{\max}^{(1)}=3.
\end{equation}

\paragraph{Case 2: Thermalized initial condition.}

We next consider an initially thermalized bond vector,
characterized by
\begin{equation}
  \langle\mathbf{r}(0)\rangle=0,
  \qquad
  \langle r^2(0)\rangle
  =\frac{2k_{\mathrm B}T}{k}.
  \label{eq:rho_initial_thermal}
\end{equation}
In this case, the initial bond vector is already distributed
according to its thermal equilibrium distribution. Consequently,
the center-of-mass MSD takes the form
\begin{equation}
\begin{aligned}
  \langle\mathbf{R}^2(t)\rangle
  =4\mathcal{D}\tau_{\mathrm{d}}\Bigg[
    -\frac{\kappa^2}{2}
    \left(1-e^{-2t/\tau_{\mathrm{g}}}\right)
    +\frac{t}{\tau_{\mathrm{d}}}
  \Bigg].
  \label{eq:RMSD_thermal}
\end{aligned}
\end{equation}
This expression differs from the deterministic case only
in the transient contribution associated with the initial
relaxation of the bond vector.

The corresponding effective dynamical exponent is
\begin{equation}
\begin{aligned}
  \nu_2(t)=
  \frac{
    \dfrac{t}{\tau_{\mathrm{d}}}
    \left[
      1-\dfrac{\kappa^2}{1+\kappa^2}
      e^{-2t/\tau_{\mathrm{g}}}
    \right]
  }{
    -\dfrac{\kappa^2}{2}
    \left(1-e^{-2t/\tau_{\mathrm{g}}}\right)
    +\dfrac{t}{\tau_{\mathrm{d}}}
  }.
  \label{eq:nu_thermal}
\end{aligned}
\end{equation}
Because the bond vector carries finite thermal variance from $t=0$, the short-time expansion acquires a quadratic rather than cubic correction, $\langle\mathbf{R}^2(t)\rangle \simeq 4\mathcal{D}\tau_{\mathrm{d}} \left[\frac{t}{(1+\kappa^2)\tau_{\mathrm{d}}} + \frac{\kappa^2}{(1+\kappa^2)^2}\left(\frac{t}{\tau_{\mathrm{d}}}\right)^2\right]$, while approaching $\langle\mathbf{R}^2(t)\rangle \simeq 4\mathcal{D}\tau_{\mathrm{d}}\left(\frac{t}{\tau_{\mathrm{d}}} - \frac{\kappa^2}{2}\right)$ at long times. Matching these asymptotes yields the corresponding crossover times:
\begin{equation}
\begin{aligned}
  \tau_1^{(2)} &= \tau_{\mathrm{d}}\frac{1+\kappa^2}{\kappa^2}, \quad 
  \tau_2^{(2)} = \frac{1}{2}\tau_{\mathrm{d}}\kappa^2,
\end{aligned}
\label{eq:crossover_thermal}
\end{equation}
where $\tau_2^{(2)} = \frac{1}{2}\tau_{\mathrm{g}}$ coincides directly with the bond-vector relaxation time for $\kappa \gg 1$.

Defining $\nu_{\max}^{(2)}=\max_{t>0}\nu_2(t)$ and
denoting its position by $t_{\max}^{(2)}$, we obtain the
following asymptotic expressions for $\kappa\gg1$:
\begin{equation}
\begin{aligned}
  \nu_{\max}^{(2)}
  \simeq 2-\sqrt{\frac{8}{3}}\,\kappa^{-1},\quad
  t_{\max}^{(2)}
  \simeq \sqrt{\frac{3}{2}}\,
  \tau_{\mathrm{d}}\kappa.
\end{aligned}
\label{eq:thermal_maximum}
\end{equation}
In this case, the effective exponent remains below the
ballistic limit for all finite $\kappa$ and $t$,
$1<\nu_2(t)<2$. Consequently, the transient dynamics
remains superdiffusive and does not enter the superballistic
regime. In the large-$\kappa$ limit,
\begin{equation}
  \lim_{\kappa\rightarrow\infty}\nu_{\max}^{(2)}=2.
\end{equation}

\paragraph{Comparison of the two initial conditions.}

The two initial conditions lead to the same normal diffusive
behavior at short and long times, but exhibit markedly
different transient dynamics. For a deterministic initial
condition, the effective exponent can reach the superballistic
regime, with $1<\nu_1(t)<3$, whereas an initially thermalized
bond vector restricts it to $1<\nu_2(t)<2$. Accordingly, the
maximum exponents approach $3$ and $2$, respectively, as
$\kappa$ increases. The initial condition also affects the
crossover times: while the upper boundary $\tau_2$ scales as
$\alpha^{-1}$ in both cases, the anomalous regime sets in
earlier for thermalized initial conditions. The corresponding MSDs, effective exponents, and crossover times
are shown in Figs.~\ref{ThieleMSDalpha}(a)-(b), while the
micromagnetic simulation parameters are specified in
Sec.~\ref{sec:simulation_details}.

The temporal extent of the transient dynamics can be tuned
through the interlayer exchange and Gilbert damping. We
consider interlayer antiferromagnetic exchange parameters
$A_{\mathrm{inter}}=-0.1$--$-10$~pJ~m$^{-1}$, covering a
range explored in previous micromagnetic studies of bilayer
skyrmions \cite{Zhang2016}, and damping parameters
$\alpha=0.01$--$0.3$, consistent with values reported for
magnetic multilayers and SAF skyrmion systems
\cite{Liu2024,Flacke2021,deSouzaSilva2025}. Since
$k=J_{\rm AF}D$, the interlayer exchange directly determines
the characteristic time $\tau_{\mathrm{d}}=\alpha D/k$.
The damping parameter, in turn, affects both
$\kappa=G/(\alpha D)$ and $\tau_{\mathrm{d}}$, thereby
influencing the magnitude and temporal extent of the transient
dynamics. The resulting parameter dependences are presented
in Figs.~\ref{ThieleMSDalpha} (c)-(d). Thus, the superballistic
transient regime depends on the initial condition and
$\kappa$, whereas the transient odd-diffusion dynamics
persists for both initial conditions.

\section{Analytical estimate of $\kappa$}
\label{sec:kappa_esitmate}

\begin{figure*}
\centering
\includegraphics[width=0.49\linewidth]{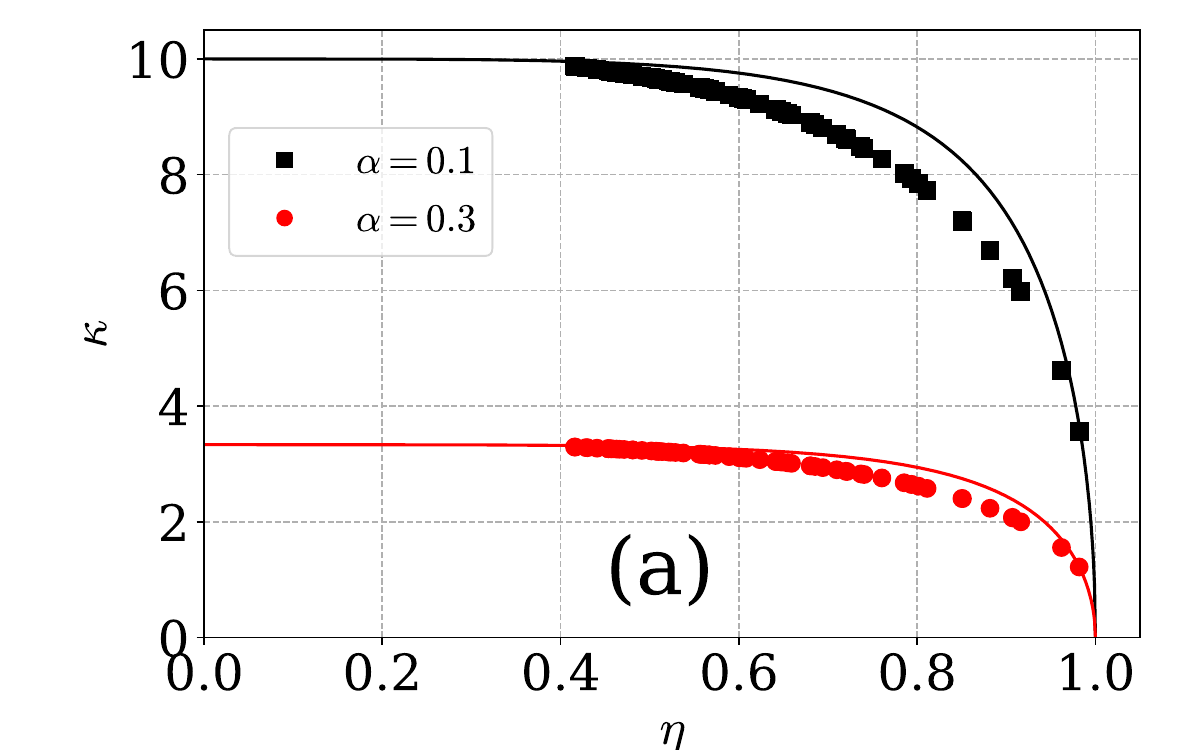}
\includegraphics[width=0.49\linewidth]{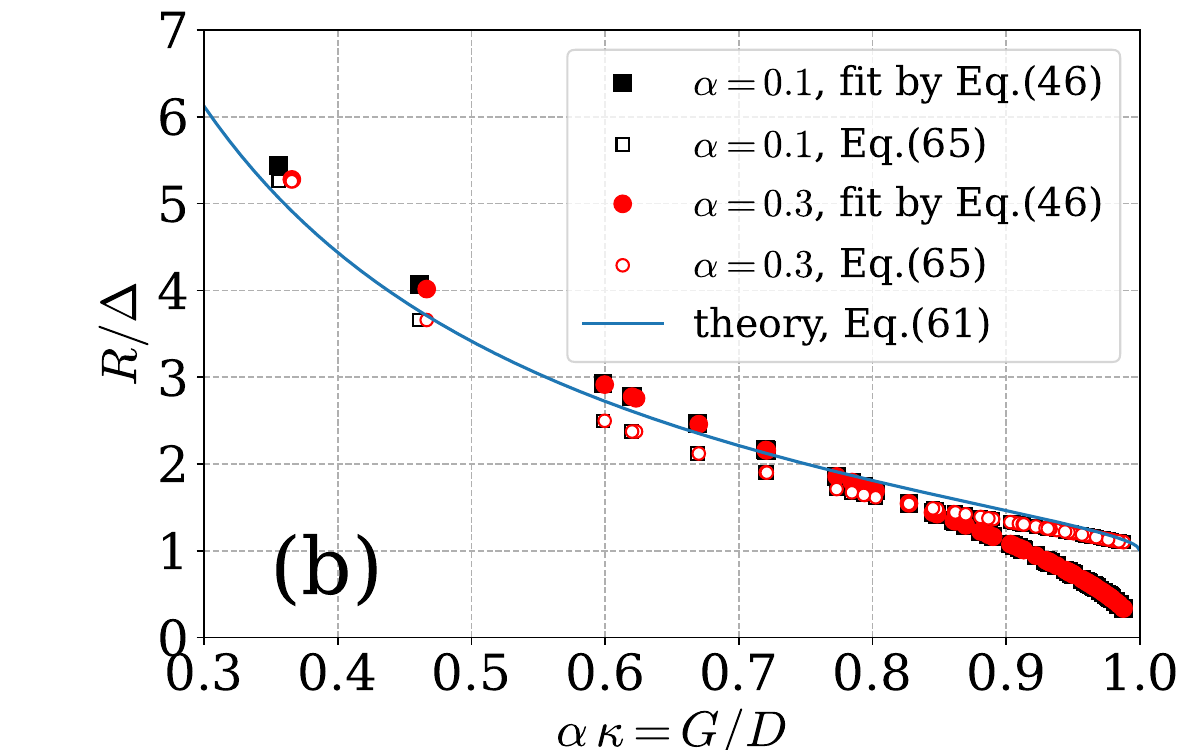}
\caption{\label{fig:kappa_parameters}
Dependence of the dimensionless gyrotropic parameter $\kappa$ on
the magnetic parameters and the skyrmion radius.
(a) $\kappa$ as a function of the reduced anisotropy parameter $\eta$
for damping constants $\alpha=0.1$ and $0.3$.
(b) The ratio of skyrmion radius $R$ to its width $\Delta$ as a function of $\kappa$ for the same damping
constants. Symbols denote the results obtained from micromagnetic
simulations.
}
\end{figure*}

The stochastic dynamics of skyrmions can be characterized by the dimensionless parameter
\begin{equation}
\kappa=\frac{G}{\alpha D},
\end{equation}
which originates from the odd-diffusive structure of the overdamped skyrmion motion, compare Eq.~\eqref{eq:odd_diffusion_tensor}. Here $G$ is the gyrovector and $D$ is the dissipative tensor entering the Thiele equation.

For a skyrmion texture, the gyrovector is given by
\begin{equation}
G=
\frac{M_s\Delta_f}{\gamma}
\int
\mathbf m\cdot
(\partial_x\mathbf m\times\partial_y\mathbf m)\,
dx\,dy
=
\frac{4\pi Q M_s\Delta_f}{\gamma},
\end{equation}
where $Q=\pm1$ is the topological charge.

The dissipative tensor can be expressed as
\begin{equation}
D=
\frac{M_s\Delta_f}{\gamma}
\int
(\partial_x\mathbf m\cdot\partial_x\mathbf m)\,
dx\,dy .
\end{equation}

To estimate this integral analytically, we employ the standard circular
domain-wall ansatz for an isolated N\'eel skyrmion \cite{Rohart2013},
\begin{equation}
\theta(r)=
2\arctan\left(e^{\frac{r-R}{\Delta}}\right)
+
2\arctan\left(e^{\frac{r+R}{\Delta}}\right)
-\pi ,
\end{equation}
where $R$ denotes the skyrmion radius and $\Delta$ is the domain-wall width.
This profile satisfies the boundary conditions $\theta(0)=\pi$ and
$\theta(r\rightarrow\infty)=0$.

For an axially symmetric texture, the dissipative tensor becomes
\begin{equation}
D=
\frac{\pi M_s\Delta_f}{\gamma}
\int_0^\infty
\left[
r\left(\frac{d\theta}{dr}\right)^2
+
\frac{\sin^2\theta}{r}
\right]dr .
\end{equation}

Using
\begin{equation}
\frac{d}{dx}
\left[
2\arctan(e^x)
\right]
=
\operatorname{sech}(x),
\end{equation}
the radial derivative reads
\begin{equation}
\frac{d\theta}{dr}
=
\frac{1}{\Delta}
\left[
\operatorname{sech}
\left(
\frac{r-R}{\Delta}
\right)
+
\operatorname{sech}
\left(
\frac{r+R}{\Delta}
\right)
\right].
\end{equation}

In the thin-wall limit $R\gg\Delta$, the dominant contribution to the
integral originates from the vicinity of the skyrmion boundary,
$r\simeq R$. In this region,
\begin{equation}
\frac{r+R}{\Delta}
\sim
\frac{2R}{\Delta}
\gg1,
\end{equation}
and therefore
\begin{equation}
\operatorname{sech}
\left(
\frac{r+R}{\Delta}
\right)
\ll
\operatorname{sech}
\left(
\frac{r-R}{\Delta}
\right).
\end{equation}

Consequently, the second term is exponentially suppressed and can be neglected,
yielding
\begin{equation}
\frac{d\theta}{dr}
\simeq
\frac{1}{\Delta}
\operatorname{sech}
\left(
\frac{r-R}{\Delta}
\right).
\end{equation}

Furthermore,
\begin{equation}
\tanh
\left(
\frac{r+R}{\Delta}
\right)
\simeq 1,
\end{equation}
which gives the standard domain-wall profile
\begin{equation}
\sin\theta
\simeq
\operatorname{sech}
\left(
\frac{r-R}{\Delta}
\right).
\end{equation}

Substituting these approximations into the dissipative tensor yields
\begin{equation}
D\simeq
\frac{\pi M_s\Delta_f}{\gamma}
\int_0^\infty
\operatorname{sech}^2
\left(
\frac{r-R}{\Delta}
\right)
\left(
\frac{r}{\Delta^2}
+
\frac{1}{r}
\right)
dr .
\end{equation}

Since the integrand is strongly localized around $r\simeq R$, the slowly
varying factors may be replaced by $r\rightarrow R$, resulting in
\begin{equation}
D\simeq
\frac{\pi M_s\Delta_f}{\gamma}
\left(
\frac{R}{\Delta^2}
+
\frac{1}{R}
\right)
\int_0^\infty
\operatorname{sech}^2
\left(
\frac{r-R}{\Delta}
\right)
dr .
\end{equation}

Introducing
\begin{equation}
u=\frac{r-R}{\Delta},
\qquad
dr=\Delta\,du,
\end{equation}
gives
\begin{equation}
D\simeq
\frac{\pi M_s\Delta_f}{\gamma}
\left(
\frac{R}{\Delta^2}
+
\frac{1}{R}
\right)
\Delta
\int_{-R/\Delta}^{\infty}
\operatorname{sech}^2u\,du .
\end{equation}

For $R\gg\Delta$, the lower integration limit may be extended to
$-\infty$,
\begin{equation}
\int_{-R/\Delta}^{\infty}
\operatorname{sech}^2u\,du
\simeq
\int_{-\infty}^{\infty}
\operatorname{sech}^2u\,du
=
2,
\end{equation}
which yields
\begin{equation}
D=
\frac{2\pi M_s\Delta_f}{\gamma}
\left(
\frac{R}{\Delta}
+
\frac{\Delta}{R}
\right).
\label{eq:D_approx}
\end{equation}

Substituting $G$ and Eq.~\eqref{eq:D_approx} into the definition of
$\kappa$, we obtain
\begin{equation}
\kappa=
\frac{2}
{\alpha
\left(
\frac{R}{\Delta}
+
\frac{\Delta}{R}
\right)}.
\end{equation}

Following Ref.~\cite{LU2023171044}, the skyrmion radius and domain-wall
width can be approximated as
\begin{equation}
R=
\pi D_{\rm DMI}
\sqrt{
\frac{A}
{16AK_{\rm eff}^2-\pi^2D_{\rm DMI}^2K_{\rm eff}}
},
\end{equation}
and
\begin{equation}
\Delta=
\frac{\pi D_{\rm DMI}}
{4K_{\rm eff}}.
\end{equation}

Introducing the dimensionless DMI parameter
\begin{equation}
\eta=
\frac{\pi D_{\rm DMI}}
{4\sqrt{AK_{\rm eff}}},
\end{equation}
one finds
\begin{equation}
\frac{R}{\Delta}
=
\frac{1}{\sqrt{1-\eta^2}},
\qquad
\frac{\Delta}{R}
=
\sqrt{1-\eta^2}.
\end{equation}
Substituting these relations into the expression for the
dimensionless gyrotropic parameter yields
\begin{equation}
\kappa=
\frac{2}
{\alpha
\left(
\frac{1}{\sqrt{1-\eta^2}}
+
\sqrt{1-\eta^2}
\right)}.
\label{eq:kappa_eta}
\end{equation}
This expression provides an analytical estimate of $\kappa$ in
terms of the reduced DMI parameter $\eta$ and the Gilbert damping
constant $\alpha$. To assess its validity and determine the
dependence of $\kappa$ on the magnetic parameters, we compare this
prediction with micromagnetic simulations.

\subsection{Micromagnetic simulation details}
\label{sec:simulation_details}

Micromagnetic simulations were performed using the \texttt{mumax+}
code \cite{Moreels2026} to model the dynamics of both synthetic
antiferromagnet (SAF) and single-layer ferromagnetic (FM)
configurations. The SAF structure consists of two adjacent ferromagnetic
layers coupled antiferromagnetically via direct interlayer exchange interaction. The material parameters used in the simulations \cite{Sampaio2013,Zhang2016,Zhang_PRB_2016}
include an intralayer ferromagnetic exchange constant of
$A_{\text{intra}} = 1.5 \times 10^{-11}~\text{J/m}$ within the FM
layers, and an interlayer antiferromagnetic (AFM) exchange constant
of $A_{\text{inter}} = -1 \times 10^{-12}~\text{J/m}$ ($J_\text{AF} = A_\text{inter}/\Delta_f$) coupling the
two layers. The interfacial Dzyaloshinskii-Moriya interaction (DMI)
strength was set to $D_\text{DMI} = 3.5 \times 10^{-3}~\text{J/m}^2$. The
layers exhibit perpendicular magnetic anisotropy characterized by a
uniaxial anisotropy constant $K_{u1} = 0.8 \times 10^6~\text{J/m}^3$
along the $\mathbf{u} = (0,0,1)$ easy axis, combined with a
saturation magnetization of $M_{\text{sat}} = 0.58 \times 10^6~\text{A/m}$.
The Gilbert damping coefficient $\alpha$ was varied between $0.1$
and $0.3$. The lateral dimensions of the simulated sample were fixed
at $80 \times 80~\text{nm}^2$. To achieve high accuracy in tracking
skyrmion positions, a dynamic spatial discretization scheme was
implemented. For the initial transient regime
($t < 10^{-3}~\text{ns}$), a fine grid with
$\Delta x = \Delta y = 0.11~\text{nm}$ was utilized, which was
subsequently switched to $\Delta x = \Delta y = 0.25~\text{nm}$
for $t \ge 10^{-3}~\text{ns}$.

The initial magnetization state was prepared by nucleating an
isolated N\'eel skyrmion at the center of each layer using the standard
circular domain-wall ansatz \cite{Rohart2013}. In the SAF
configuration, these skyrmions were initialized with opposite core
polarizations and a $180^{\circ}$ relative shift in their helicity.
For comparison, a corresponding single-layer FM variant was
simulated under identical intrinsic parameters. The instantaneous
position of the skyrmion core was determined by calculating the
center of mass of the absolute value of the topological charge
density, restricted to the localized region where the out-of-plane
magnetization component $m_z$ opposes the uniform background
direction. To ensure statistical significance, more than 500
individual trajectories were simulated and analyzed for both the
SAF and single-layer FM variants.

\subsection{Comparison with micromagnetic simulations}
\label{sec:kappa_comparison}

Figure~\ref{fig:kappa_parameters}(a) compares the analytical
prediction of Eq.~\eqref{eq:kappa_eta} with micromagnetic simulation
results for $\alpha=0.1$ and $0.3$. The analytical expression
captures the dependence of $\kappa$ on the reduced DMI parameter
$\eta$, predicting a decrease in $\kappa$ as $\eta$ approaches
unity. Smaller damping yields larger values of $\kappa$, which can
substantially exceed unity. Importantly, the micromagnetic results
show that the gyrotropic and dissipative coefficients, $G$ and $D$,
remain nearly unchanged when $\alpha$ is varied. Thus, the Gilbert
damping provides an independent means of tuning
$\kappa=G/(\alpha D)$ and, consequently, the strength of odd
diffusion.

Figure~\ref{fig:kappa_parameters}(b) shows the ratio of the skyrmion
radius $R$ to its width $\Delta$ as a function of
$\alpha\kappa=G/D$ for the same damping constants. The analytical
prediction agrees well with the micromagnetic results, confirming
the dependence of the gyrotropic-to-dissipative ratio on the
skyrmion size. Together, these results show that the strength of
odd diffusion can be controlled through both the magnetic
parameters governing the skyrmion profile and the Gilbert damping.


\section{Driven first-passage dynamics}
\label{sec:driven_FPT}

\subsection{Driven stochastic dynamics}
\label{sec:driven_dynamics}

We now consider the current-driven dynamics of the coupled SAF
skyrmions. The deterministic forces are taken to be identical for the
two layers, $\mathbf F_1=\mathbf F_2=\mathbf F_{\mathrm{SOT}}$, so that
the current induces a common drift of the skyrmion pair. Introducing
the center-of-mass and relative coordinates,
\begin{equation}
\mathbf R=\frac{\mathbf r_1+\mathbf r_2}{2},
\qquad
\mathbf r=\mathbf r_1-\mathbf r_2,
\end{equation}
the coupled stochastic Thiele equations can be rewritten as
\begin{align}
\dot{\mathbf R}
&=
\mathbf v
+
\frac{1}{2}
\left(
\hat{\Gamma}_1^{-1}\boldsymbol{\eta}_1
+
\hat{\Gamma}_2^{-1}\boldsymbol{\eta}_2
\right),
\\
\dot{\mathbf r}
&=
-\frac{2}{\tau_m}\mathbf r
+
\hat{\xi}_{r}(t),
\end{align}
where $\mathbf v$ is the asymptotic drift velocity of the SAF pair
and $\hat{\xi}_{r}(t)$ denotes the effective noise acting on the
relative coordinate.

The relative coordinate therefore undergoes Ornstein--Uhlenbeck
relaxation with the characteristic timescale $\tau_m$. We consider
transport over times much longer than this relaxation time,
$t\gg\tau_m$, so that the internal degree of freedom has reached
thermal equilibrium. In this regime, the center-of-mass motion can be
described by an effective drift--diffusion process with the asymptotic
diffusion coefficient derived below.

\subsection{Long-time effective diffusion}
\label{sec:long_time_diffusion}

The first-passage problem considered below concerns transport on time
scales much longer than the internal relaxation time,
$t\gg\tau_m$. In this regime, the relative coordinate of the coupled
SAF skyrmions has relaxed to its thermal equilibrium distribution,
while the center-of-mass coordinate exhibits asymptotic diffusion.
The corresponding long-time diffusion coefficient is
\begin{equation}
\mathcal D_{\rm long}
=
\frac{k_{\mathrm B}T}{2\alpha D}.
\label{eq:D_long_FPT}
\end{equation}
Notably, the long-time diffusion coefficient is independent of the
gyrotropic parameter $\kappa$. The role of $\kappa$ is instead to
determine the crossover between the short- and long-time diffusive
regimes. In particular,
\begin{equation}
\mathcal D_{\rm long}
=
(1+\kappa^2)\mathcal D_{\rm short},
\end{equation}
so that increasing $|\kappa|$ enhances the separation between the
short- and long-time diffusion coefficients.

In the long-time regime, the longitudinal center-of-mass motion can
therefore be reduced to an effective one-dimensional drift--diffusion
process,
\begin{equation}
\dot X
=
v+\sqrt{2\mathcal D_{\rm long}}\,\xi(t),
\qquad
\langle\xi(t)\xi(t')\rangle
=
\delta(t-t'),
\label{eq:effective_1D_FPT}
\end{equation}
where $X$ is the displacement along the racetrack and $v$ is the
asymptotic drift velocity of the skyrmion pair. This reduction is
valid provided that the relevant transport and first-passage times
are sufficiently long compared with $\tau_m$. The first-passage
statistics of this effective process are considered below.

\subsection{First-passage-time statistics and temporal spreading}
\label{sec:FPT_statistics}

We consider a skyrmion injected at $X=0$ and a detector located at
$X=L>0$. The longitudinal first-passage time $\tau$ is defined as
the first time at which the skyrmion reaches the detector,
\begin{equation}
\tau=\inf\{t>0:X(t)=L\}.
\label{eq:first_passage_time}
\end{equation}

For the effective drift--diffusion process, the first-passage-time
probability density for $v>0$ is given by the inverse-Gaussian
distribution~\cite{redner2001guide},
\begin{equation}
p(\tau)
=
\frac{L}
{\sqrt{4\pi\mathcal D \tau^3}}
\exp\left[
-\frac{(L-v\tau)^2}
{4\mathcal D \tau}
\right],
\label{eq:FPT_distribution}
\end{equation}
where $v$ is the effective drift velocity and $\mathcal D$ is the
long-time diffusion coefficient. The first two moments of this
distribution are
\begin{equation}
\langle \tau\rangle
=
\frac{L}{v},
\qquad
\operatorname{Var}(\tau)
=
\frac{2\mathcal D L}{v^3}.
\label{eq:FPT_moments}
\end{equation}
The mean first-passage time is determined by the drift velocity,
whereas the variance quantifies the stochastic broadening of the
arrival-time distribution. Accordingly, the temporal spreading
is characterized by the standard deviation
\begin{equation}
\sigma_\tau
=
\sqrt{\operatorname{Var}(\tau)}
=
\sqrt{\frac{2\mathcal D L}{v^3}}.
\label{eq:temporal_spreading}
\end{equation}

\subsection{Transverse escape}
\label{sec:transverse_FPT}

In a finite-width racetrack, longitudinal arrival at the detector is
not the only possible transport failure. Thermal fluctuations can also
drive the skyrmion toward a lateral edge of the racetrack. Importantly, this
transverse spreading persists for SAF skyrmions despite the
compensation of their mean gyrotropic forces.

In the long-time regime, the transverse motion is described by
drift-free diffusion,
\begin{equation}
\dot Y=\sqrt{2\mathcal D}\,\xi_y(t),
\qquad
\langle\xi_y(t)\xi_y(t')\rangle=\delta(t-t'),
\label{eq:transverse_diffusion}
\end{equation}
where $\mathcal D$ is the long-time diffusion coefficient. The
transverse escape problem is then equivalent to the classical
first-passage problem of diffusion in a finite interval with two
absorbing boundaries~\cite{redner2001guide}. For a racetrack of width
$W$, with absorbing boundaries at $Y=\pm W/2$, the survival probability
for a skyrmion initially located at the center of the track is
\begin{equation}
S_\perp(t)
=
\frac{4}{\pi}
\sum_{n=0}^{\infty}
\frac{(-1)^n}{2n+1}
\exp\left[
-\frac{(2n+1)^2\pi^2\mathcal D t}{W^2}
\right].
\label{eq:transverse_survival}
\end{equation}
The corresponding probability of lateral escape by time $t$ is
\begin{equation}
P_{\rm esc}(t)=1-S_\perp(t).
\label{eq:transverse_escape_probability}
\end{equation}
The survival probability decays on a characteristic timescale of
order
\begin{equation}
\tau_\perp\sim\frac{W^2}{\mathcal D},
\end{equation}
consistent with the standard diffusive exit-time scale for a finite
interval~\cite{redner2001guide}. For a skyrmion starting at the center
of the racetrack, the exact mean transverse first-passage time is
\begin{equation}
\langle \tau_\perp\rangle
=
\frac{W^2}{8\mathcal D}.
\label{eq:transverse_mean_FPT}
\end{equation}

The longitudinal and transverse first-passage processes therefore
describe complementary aspects of information delivery. A successful
detection requires the skyrmion to reach $X=L$ before the current pulse
terminates while simultaneously remaining within the racetrack
boundaries. Within the long-time drift--diffusion description, the
corresponding detection probability can be expressed as
\begin{equation}
P_{\rm det}(t_p)
=
\int_0^{t_p}
p_\parallel(\tau)\,
S_\perp(\tau)\,d\tau,
\label{eq:full_detection_probability}
\end{equation}
where $p_\parallel(\tau)$ is the longitudinal first-passage-time density
of Eq.~(\ref{eq:FPT_distribution}). Thus, longitudinal arrival and
transverse escape provide two complementary stochastic channels that
can limit reliable information transport.

\section{Spatial and temporal spreading in SAF and FM diffusion}
\label{sec:transport_reliability}

Having established the diffusion properties of SAF skyrmions, we now examine how their stochastic dynamics affects transport along a racetrack. In particular, we compare the spatial and temporal spreading of SAF and FM skyrmions under an applied driving force. This comparison allows us to distinguish between the effects of drift velocity and diffusion on the transport statistics.

\subsection{Drift velocity}
\label{sec:drift_velocity}

We consider the current-driven motion of FM and SAF skyrmions
under spin--orbit torque. The corresponding driving force is written as
\begin{equation}
\mathbf F_{\mathrm{SOT}}
=
F
(\cos\psi,\sin\psi),
\label{eq:F_SOT_FPT}
\end{equation}
where $F$ is proportional to the applied current density and
$\psi$ is the spin-polarization angle.

\begin{figure}
\centering
\includegraphics[width=\linewidth]{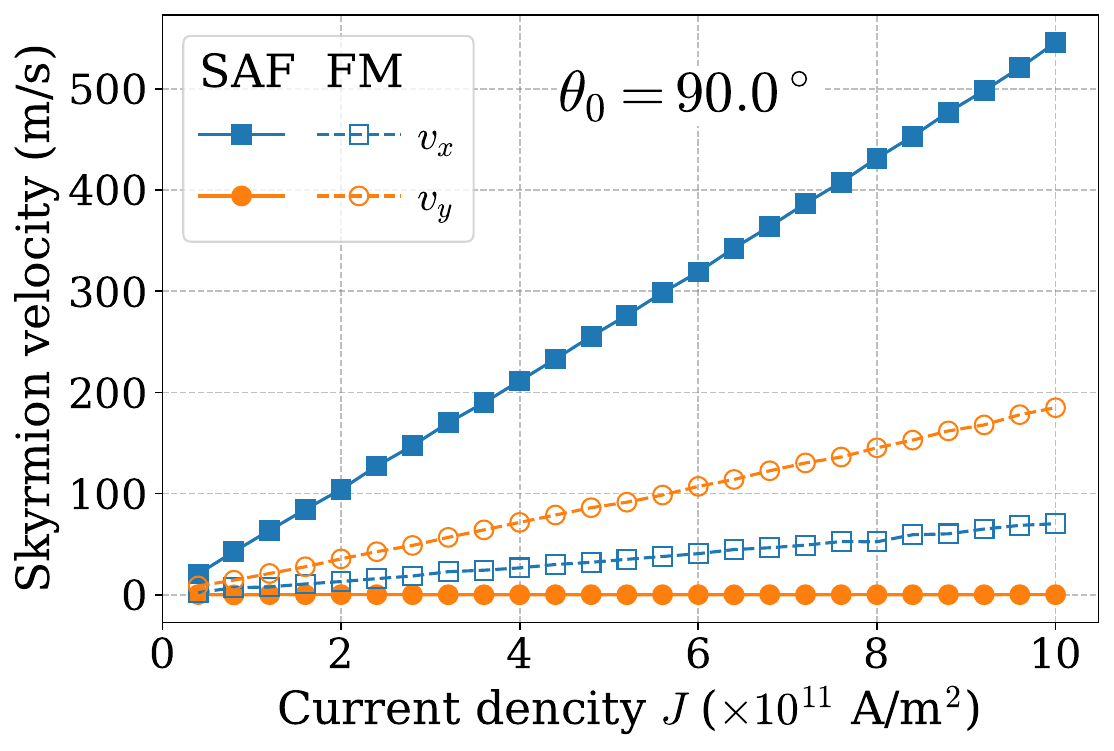}
\includegraphics[width=\linewidth]{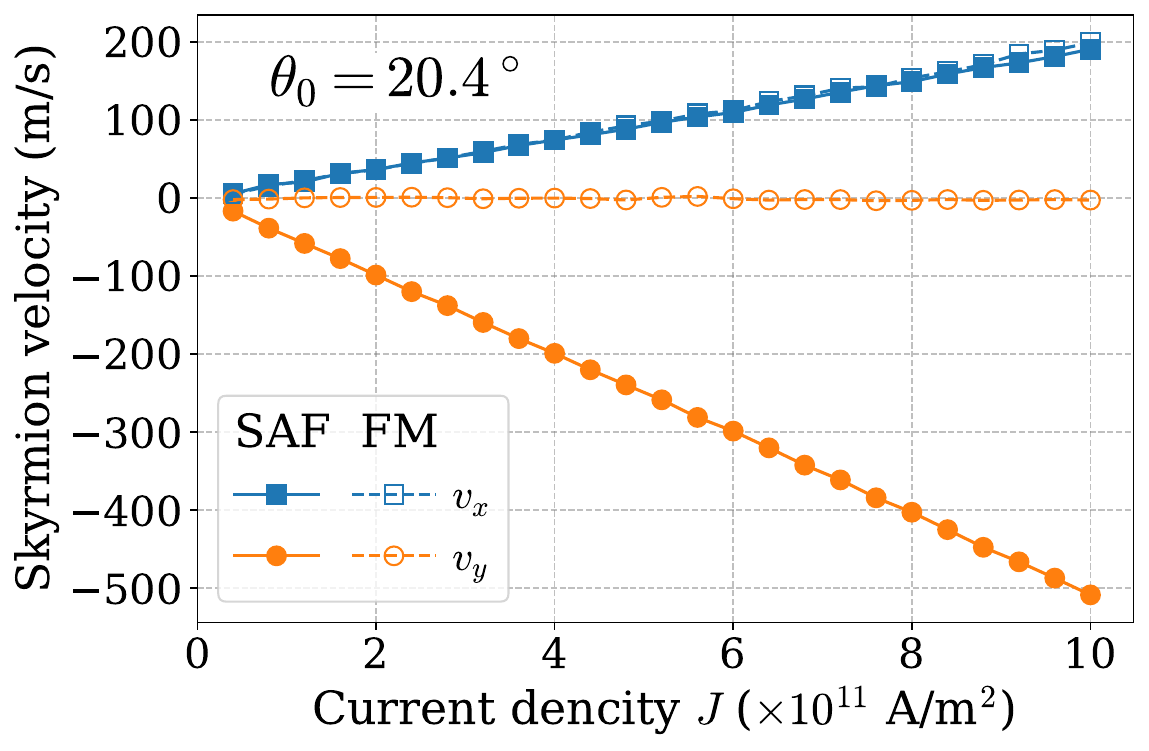}
\caption{ SAF and FM skyrmion velocity as a function of current density $J$ at fixed layer polarization angle (a) $\theta_0=90^\circ$ and (b) $\theta_0=20.4^\circ$. In all cases, fixed heavy-metal layer thickness is 1 nm.}. 
\label{SkyrmoinVelocityCurrent}
\end{figure}

\begin{figure}
\centering
\includegraphics[width=\linewidth]{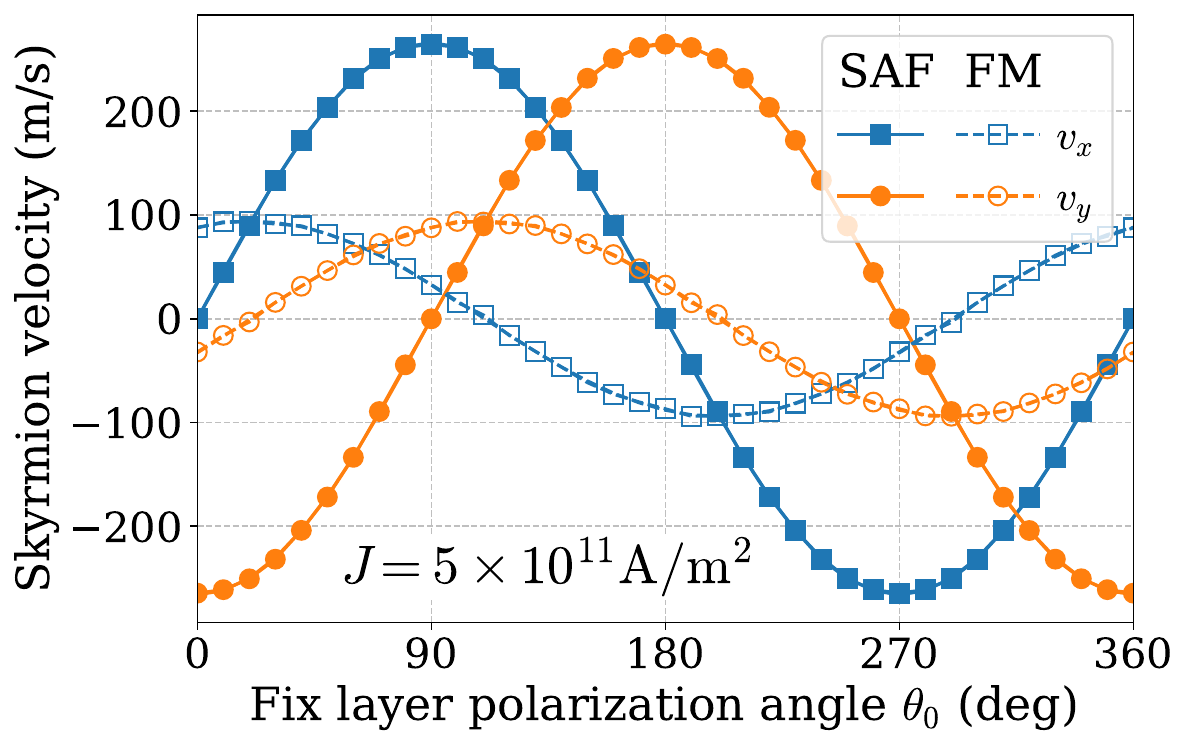}
\caption{ SAF and FM skyrmion velocity as a function of fixed layer polarization angle $\theta_0$ at current density $J = 5 \times 10^{11} \text{A/m}^2$. Fixed heavy-metal layer thickness is 1 nm.}. 
\label{SkyrmionVelocityTheta0}
\end{figure}

For an isolated FM skyrmion, the overdamped Thiele equation is
\begin{equation}
\left(
\alpha D\hat I
+
G\hat\varepsilon
\right)
\mathbf v_{\mathrm{FM}}
=
\mathbf F_{\mathrm{SOT}}.
\label{eq:FM_Thiele_velocity}
\end{equation}
Using
\[
\left(
\alpha D\hat I+G\hat\varepsilon
\right)^{-1}
=
\frac{
\alpha D\hat I-G\hat\varepsilon
}{
(\alpha D)^2+G^2
},
\]
the longitudinal and transverse velocity components are
\begin{align}
v_{\mathrm{FM},x}
&=
\frac{
\alpha D F\cos\psi
+
G F\sin\psi
}{
(\alpha D)^2+G^2
},
\\
v_{\mathrm{FM},y}
&=
\frac{
\alpha D F\sin\psi
-
G F\cos\psi
}{
(\alpha D)^2+G^2
}.
\end{align}
For comparison with racetrack transport, we choose the spin-polarization
angle such that the transverse velocity vanishes,
\begin{equation}
\tan\psi=\frac{G}{\alpha D}=\kappa.
\label{eq:Hall_free_condition}
\end{equation}
The resulting longitudinal drift velocity is therefore
\begin{equation}
v_{\mathrm{FM}}
=
\frac{F}
{\alpha D\sqrt{1+\kappa^2}}.
\label{eq:vFM_SI}
\end{equation}

For a compensated SAF skyrmion pair, the gyrotropic contributions
of the two layers have opposite signs. After relaxation of the
relative coordinate, these contributions cancel in the center-of-mass
equation, giving
\begin{equation}
\alpha D\,\mathbf v_{\mathrm{SAF}}
=
\mathbf F_{\mathrm{SOT}}.
\label{eq:SAF_Thiele_velocity}
\end{equation}
The corresponding longitudinal velocity is
\begin{equation}
v_{\mathrm{SAF}}
=
\frac{F}{\alpha D}.
\label{eq:vSAF_SI}
\end{equation}
Thus, for the same driving force,
\begin{equation}
\frac{v_{\mathrm{SAF}}}
     {v_{\mathrm{FM}}}
=
\sqrt{1+\kappa^2}.
\label{eq:velocity_ratio}
\end{equation}
The velocity enhancement of the SAF pair therefore originates from
the compensation of the gyrotropic response and is governed by the
same dimensionless parameter $\kappa$ that controls the odd-diffusive
dynamics.

To further validate the analytical predictions, we performed
micromagnetic simulations of current-driven SAF and FM skyrmion
dynamics. Figure~\ref{SkyrmoinVelocityCurrent} shows the
longitudinal and transverse velocity components as functions of
the current density for two fixed polarization angles, while
Fig.~\ref{SkyrmionVelocityTheta0} illustrates their dependence on
the polarization angle at a fixed current density. These results
confirm the different velocity responses of SAF and FM skyrmions
and demonstrate that the direction of FM skyrmion motion can be
controlled by tuning the spin polarization.

\subsection{Spatial and temporal spreading}
\label{sec:transport_reliability_FPT}

We now compare the spatial and temporal spreading of FM and SAF
skyrmions in the long-time regime relevant for racetrack operation.
The corresponding diffusion coefficients are obtained from the
asymptotic stochastic dynamics discussed in
Sec.~\ref{sec:long_time_diffusion}. For an isolated FM skyrmion,
the diffusion coefficient is
\begin{equation}
\mathcal D_{\mathrm{FM}}
=
\frac{k_{\mathrm B}T}
{\alpha D(1+\kappa^2)},
\label{eq:DFM_FPT}
\end{equation}
whereas for the compensated SAF pair,
\begin{equation}
\mathcal D_{\mathrm{SAF}}
=
\frac{k_{\mathrm B}T}
{2\alpha D}.
\label{eq:DSAF_FPT}
\end{equation}
Thus, although the short-time diffusion of the SAF pair depends on
$\kappa$, its asymptotic diffusion coefficient is independent of
$\kappa$. The ratio of the asymptotic diffusion coefficients is
\begin{equation}
\frac{\mathcal D_{\mathrm{SAF}}}
     {\mathcal D_{\mathrm{FM}}}
=
\frac{1+\kappa^2}{2}.
\label{eq:diffusion_ratio_FPT}
\end{equation}

For a detector located at a distance $L$ from the injection point,
we first consider the spatial spreading of the skyrmion position
during the mean transport time $t_p=L/v$. For a drift--diffusion
process, the variance of the longitudinal coordinate is
$2\mathcal D t_p$. The corresponding spatial spreading is therefore
\begin{equation}
\sigma_x
=
\sqrt{2\mathcal D t_p}
=
\sqrt{\frac{2\mathcal D L}{v}}.
\label{eq:spatial_spreading_FPT}
\end{equation}
Using the drift velocities obtained in
Sec.~\ref{sec:drift_velocity}, the ratio of the spatial spreading
for SAF and FM skyrmions becomes
\begin{equation}
\frac{\sigma_x^{\mathrm{SAF}}}
     {\sigma_x^{\mathrm{FM}}}
=
\sqrt{
\frac{\mathcal D_{\mathrm{SAF}}v_{\mathrm{FM}}}
     {\mathcal D_{\mathrm{FM}}v_{\mathrm{SAF}}}
}
=
\sqrt{\frac{\sqrt{1+\kappa^2}}{2}}.
\label{eq:spatial_spreading_ratio_FPT}
\end{equation}

We next consider the temporal spreading of the arrival-time
distribution. The longitudinal first-passage statistics are
described by the drift--diffusion process derived in
Sec.~\ref{sec:FPT_statistics}. For a constant drift velocity $v$
and diffusion coefficient $\mathcal D$, the mean first-passage
time and its variance are
\begin{equation}
\langle T\rangle=\frac{L}{v},
\qquad
\operatorname{Var}(T)
=
\frac{2\mathcal D L}{v^3}.
\label{eq:FPT_moments_reliability}
\end{equation}
The temporal spreading, defined as the standard deviation of the
first-passage-time distribution, is thus
\begin{equation}
\sigma_\tau
=
\sqrt{\operatorname{Var}(T)}
=
\sqrt{\frac{2\mathcal D L}{v^3}}.
\label{eq:temporal_spreading_FPT}
\end{equation}
The ratio of temporal spreading for SAF and FM skyrmions is
\begin{equation}
\frac{\sigma_\tau^{\mathrm{SAF}}}
     {\sigma_\tau^{\mathrm{FM}}}
=
\sqrt{
\frac{\mathcal D_{\mathrm{SAF}}v_{\mathrm{FM}}^3}
     {\mathcal D_{\mathrm{FM}}v_{\mathrm{SAF}}^3}
}
=
\frac{1}{\sqrt{2\sqrt{1+\kappa^2}}}.
\label{eq:temporal_spreading_ratio_FPT}
\end{equation}

These two ratios reveal distinct effects of the enhanced SAF drift
and its asymptotic diffusion. The spatial spreading of the SAF pair
increases relative to that of an FM skyrmion for
$\kappa>\sqrt{3}$, whereas its temporal spreading is reduced for
all values of $\kappa$. Thus, the faster drift of the SAF pair
reduces fluctuations in the arrival time, even when its spatial
distribution becomes broader. Both relative spreading measures
are independent of the detector distance $L$, the temperature $T$,
and the magnitude of the driving force, provided that the system
remains in the same asymptotic drift--diffusion regime.

\begin{figure*}
\centering
\includegraphics[width=\linewidth]{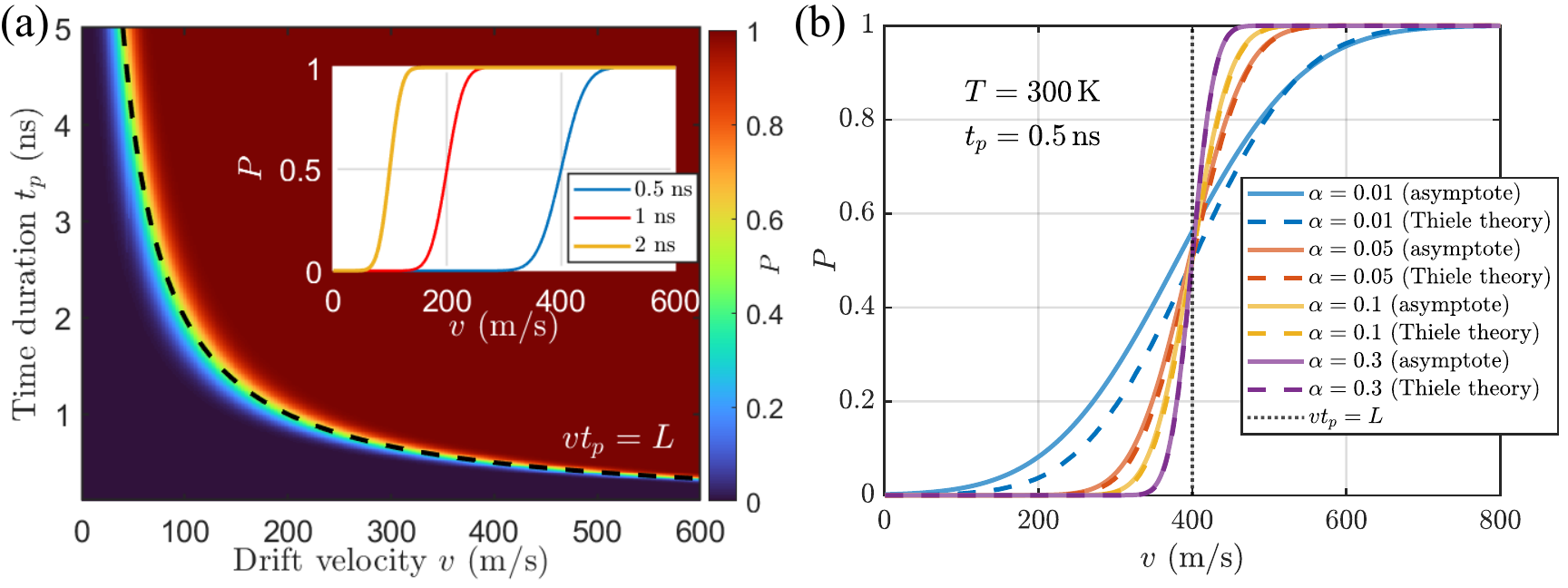}
\caption{
Detector activation probability. (a) Probability \(P=\Pr(T<t_p)\) as a function of drift velocity \(v\) and pulse duration \(t_p\). The dashed line indicates the deterministic condition \(vt_p=L\). Inset: activation probability versus drift velocity for different pulse durations, showing the characteristic sigmoid response. (b) Activation probability versus drift velocity for different Gilbert damping parameters \(\alpha\), corresponding to different materials. Solid and dashed curves show the long-time asymptotic prediction and the results of Monte Carlo simulations based on the full stochastic Thiele equations, respectively. The vertical dotted line marks \(vt_p=L\).
}
\label{fig:sigmoid}
\end{figure*}

\section{Probabilistic operation}
\label{sec:probabilistic_operation}

The same first-passage framework can be used to realize a tunable
probabilistic operation. We consider a skyrmion injected at $X=0$
and a detector positioned at $X=L$. A current pulse of duration
$t_p$ drives the skyrmion toward the detector, and the device output
is defined as a binary variable depending on whether the detector
is reached during the pulse. The probability of an active output is
therefore
\begin{equation}
P
=
\Pr(T<t_p)
=
\int_0^{t_p}p(T)\,dT,
\label{eq:probability_FPT}
\end{equation}
where $p(T)$ is the first-passage-time distribution given by
Eq.~\eqref{eq:FPT_distribution}~\cite{redner2001guide}.
In the long-time drift--diffusion regime, this expression provides
the activation probability directly from the effective drift
velocity and diffusion coefficient.

Figure~\ref{fig:sigmoid}(a) illustrates the resulting probabilistic
response as a function of the drift velocity $v$ and pulse duration
$t_p$. For a fixed detector position, increasing either the drift
velocity or the pulse duration enhances the probability of reaching
the detector. The dashed curve marks the deterministic arrival
condition
$v t_p = L$, which defines the threshold for detector activation in the absence
of fluctuations. Thermal fluctuations smooth this deterministic
boundary, producing a continuous transition between low and high
activation probabilities. The inset shows the corresponding
sigmoid-like dependences on $v$ for several pulse durations.
Increasing $t_p$ shifts the transition toward lower drift velocities,
demonstrating that the activation probability can be controlled
through the duration of the current pulse.

To examine the influence of material parameters on the probabilistic
response, Fig.~\ref{fig:sigmoid}(b) compares the activation
probability for different values of the Gilbert damping parameter
$\alpha$. The calculations are performed at $T=300\,\mathrm{K}$,
with a detector distance $L=200\,\mathrm{nm}$ and a fixed pulse
duration $t_p=0.5\,\mathrm{ns}$. For each value of $\alpha$,
we compare the long-time asymptotic prediction with the results
obtained from the full stochastic dynamics. The solid curves
represent the asymptotic first-passage probability calculated
using the inverse-Gaussian distribution of
$v t_p = L$, with the SAF diffusion coefficient
$\mathcal D_{\mathrm{SAF}}$ given by Eq.~\eqref{eq:DSAF_FPT}.
The dashed curves are obtained from Monte Carlo simulations
of the coupled stochastic Thiele equations
\eqref{eq:Rdot} and~\eqref{eq:rdot}, which explicitly account
for the dynamics of both the center-of-mass coordinate
$\mathbf R$ and the relative (bond) vector $\mathbf r$.

In the Monte Carlo calculations, an ensemble of $N=5000$ trajectories
is generated with the initial bond vector sampled from its thermal
equilibrium distribution,
\begin{equation}
\langle r_x^2(0)\rangle
=
\langle r_y^2(0)\rangle
=
\frac{k_{\mathrm B}T}{k}.
\end{equation}
The stochastic equations are then numerically integrated over
the pulse duration. For each trajectory, the longitudinal
center-of-mass coordinate is written as
\begin{equation}
X_i(t)=vt+X_{\mathrm{noise},i}(t),
\end{equation}
where $X_{\mathrm{noise},i}(t)$ is the stochastic displacement
obtained by numerically integrating the coupled equations of motion
for the center-of-mass coordinate and the bond vector,
Eq.~(\ref{eq:rdot}). A trajectory is counted
as an activation event if the detector is reached at any time
during the pulse,
\begin{equation}
\max_{0\leq t\leq t_p}X_i(t)\geq L.
\end{equation}
The corresponding activation probability is evaluated as
\begin{equation}
P(v,t_p)
=
\frac{1}{N}
\sum_{i=1}^{N}
\Theta\left[
\max_{0\leq t\leq t_p}X_i(t)-L
\right],
\label{eq:probability_MC}
\end{equation}
where $\Theta(x)$ is the Heaviside step function. In contrast
to the asymptotic description, this procedure accounts explicitly
for the finite-time evolution of the internal coordinate and
its coupling to the center-of-mass motion, without assuming
a constant effective diffusion coefficient throughout the pulse.

The comparison in Fig.~\ref{fig:sigmoid}(b) demonstrates how
the material-dependent diffusion amplitude and relaxation
timescale influence the probabilistic response. In particular,
the asymptotic description becomes insufficient when the pulse
duration is comparable to the crossover timescale between the
short- and long-time diffusive regimes. Varying $\alpha$ changes
the odd parameter
$\kappa$,
and consequently modifies both the ratio of the asymptotic
diffusion coefficients and the characteristic relaxation time
$\tau_{\mathrm{g}}=(1+\kappa^2)\tau_{\mathrm{d}}$.
Thus, the activation probability depends not only on the
long-time diffusion coefficient but also on whether the
corresponding diffusive regime is reached within the applied
pulse duration. The vertical dotted line in Fig.~\ref{fig:sigmoid}(b)
indicates the deterministic arrival condition $vt_p=L$.

The output probability can therefore be tuned through several
independent parameters. The current density controls the drift
velocity, while the pulse duration provides an additional
dynamical control of the activation probability. The detector
position $L$ constitutes a further device-level design parameter
set during fabrication. In addition, the material parameters
control the diffusion amplitude and the crossover timescale,
providing further means of adjusting the probabilistic response.
Consequently, repeated application of current pulses to a single
skyrmion can produce a sequence of binary outputs with a
controllable probability $P$.

This provides a direct route from first-passage dynamics to
probabilistic spintronic operation. The randomness of the binary
output originates from the intrinsic stochasticity of skyrmion
transport, while its mean probability can be tuned through the
driving conditions, pulse duration, and material parameters.
The same first-passage framework therefore describes both
reliable information delivery and probabilistic operation,
allowing the stochastic nature of the transport to be exploited
rather than suppressed in probabilistic computing architectures
\cite{Camsari2017,Camsari2019,Grollier2020,Mohseni2022,
Finocchio2024,Zhang2025}.

\bibliography{Stochastic}